\documentclass[
    reprint,
    amsmath,amssymb,
    aps,physrev,
    superscriptaddress,
    floatfix,
    longbibliography
]{revtex4-2}
\usepackage{mysty}
\usepackage{xcolor}
\newcommand{\rev}[1]{\textcolor{black}{#1}}

\usepackage[capitalise]{cleveref}
\hypersetup{hidelinks}

\newcommand{\rank}{\operatorname{rank}}

\newcommand{\mcal}{\mathcal}

\newcommand{\bb}{\mathbb}
\newcommand{\bd}{\boldsymbol}

\newcommand{\C}{\mathbb C}
\newcommand{\R}{\mathbb R}

\newcommand{\vect}{\operatorname{vec}}
\newcommand{\skw}{\operatorname{skew}}
\newcommand{\skwz}{\operatorname{skew}_0}
\newcommand{\Tr}{\operatorname{Tr}}

\newcommand{\Real}{\operatorname{Re}}
\newcommand{\Imag}{\operatorname{Im}}

\begin{document}

\title{Gauge-Invariant Learning of Mixed Quantum States with Locally Purified Tensor Networks}
\author{Yuanwei Zhang}
\affiliation{School of Mathematical Sciences, Shanghai Jiao Tong University, Shanghai, China}

\author{Pei Zeng}
\affiliation{Institute of Natural Sciences, Shanghai Jiao Tong University, Shanghai, China}
\affiliation{School of Physics and Astronomy, Shanghai Jiao Tong University, Shanghai, China}

\author{Jian-Feng Cai}
\affiliation{Department of Mathematics, The Hong Kong University of Science and Technology, Hong Kong}
\affiliation{IAS Center for AI for Scientific Discoveries, The Hong Kong University of Science and Technology, Hong Kong}

\author{Xiaoqun Zhang}
\email[Contact author: ]{xqzhang@sjtu.edu.cn}
\affiliation{School of Mathematical Sciences, Shanghai Jiao Tong University, Shanghai, China}
\affiliation{Institute of Natural Sciences, Shanghai Jiao Tong University, Shanghai, China}

\begin{abstract}
Quantum state tomography, an essential tool for characterizing quantum systems, can benefit from compact representations that exploit state structure to improve computational and sample efficiency. Locally purified tensor networks offer such an efficient representation while preserving positivity by construction, but their bond and Kraus gauge redundancies can make Euclidean optimization depend on the chosen representative parameterization. In this work, we characterize these redundancies through a quotient geometry perspective and develop a Riemannian optimization framework that jointly accounts for both gauge freedoms. Within this framework, we develop Riemannian gradient and conjugate-gradient algorithms for quantum state tomography, using a metric informed by the surrounding core tensors to guide updates while ensuring invariance under gauge transformations. \textcolor{black}{Numerical benchmarks on spin-chain ground states and locally noisy mixed states demonstrate faster convergence and more accurate reconstruction, together with improved sample efficiency in finite-shot experiments. On a $96$-qubit kicked-Ising benchmark using experimental data from the IBM Brisbane processor, our method achieves around $30\%$ higher reconstruction score than the state-of-the-art tensor-network tomography method.}
\end{abstract}

\maketitle

\begin{figure*}[t]
    \centering
    \renewcommand{\subcapsize}{\fontsize{9}{11}\selectfont}
    \setlength{\subfigcapskip}{2pt}
    \subfigure[]{%
        \begin{minipage}[b][75mm][b]{0.306\textwidth}
        \centering
        \includegraphics[width=0.95\linewidth]{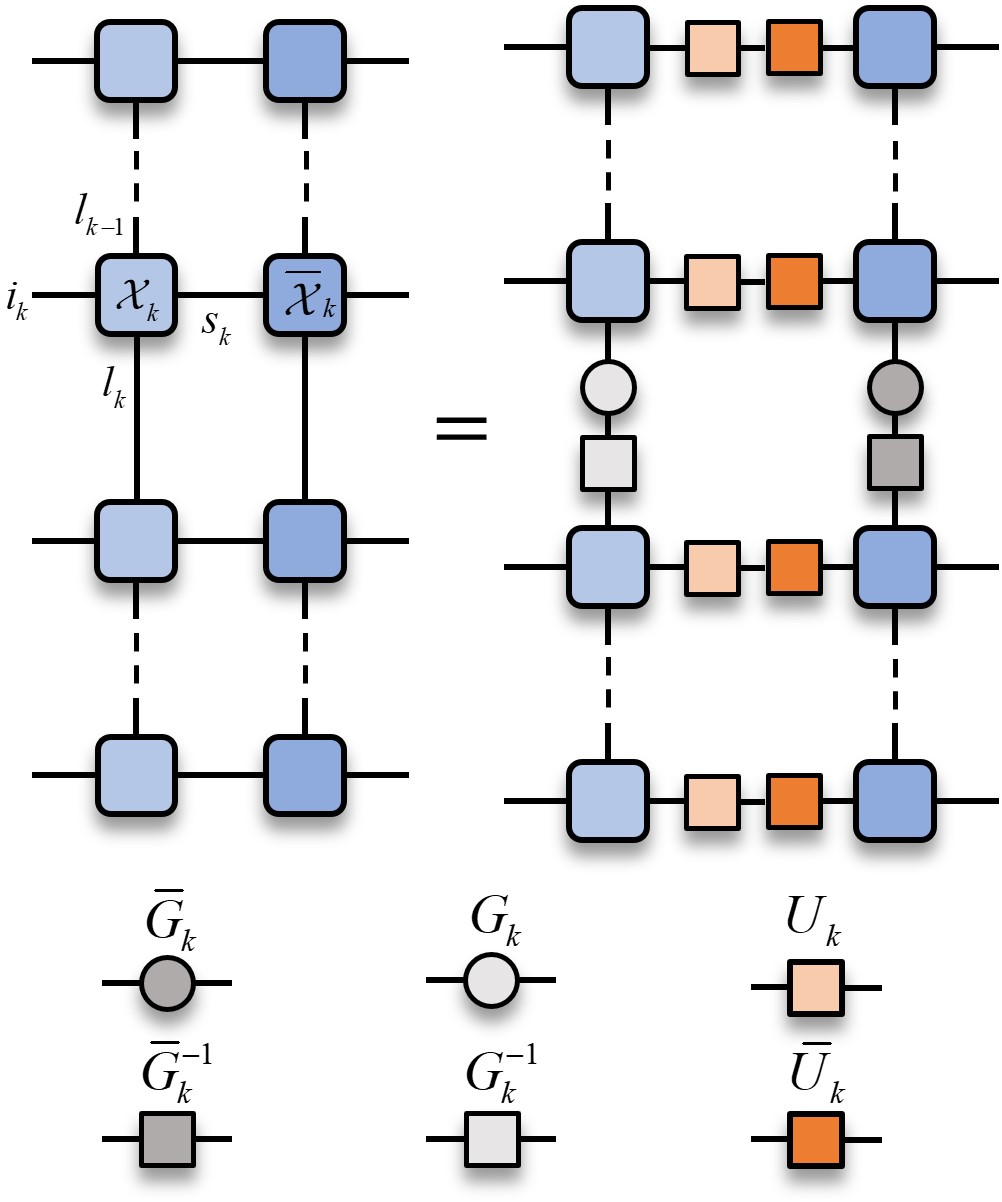}
        \par\vspace*{5.5mm}
        \end{minipage}%
        \label{subfig:lpdo-gauge-invariance}}%
    \hspace{0.012\textwidth}%
    \subfigure[]{%
        \begin{minipage}[b][75mm][b]{0.279\textwidth}
        \centering
        \includegraphics[width=0.95\linewidth]{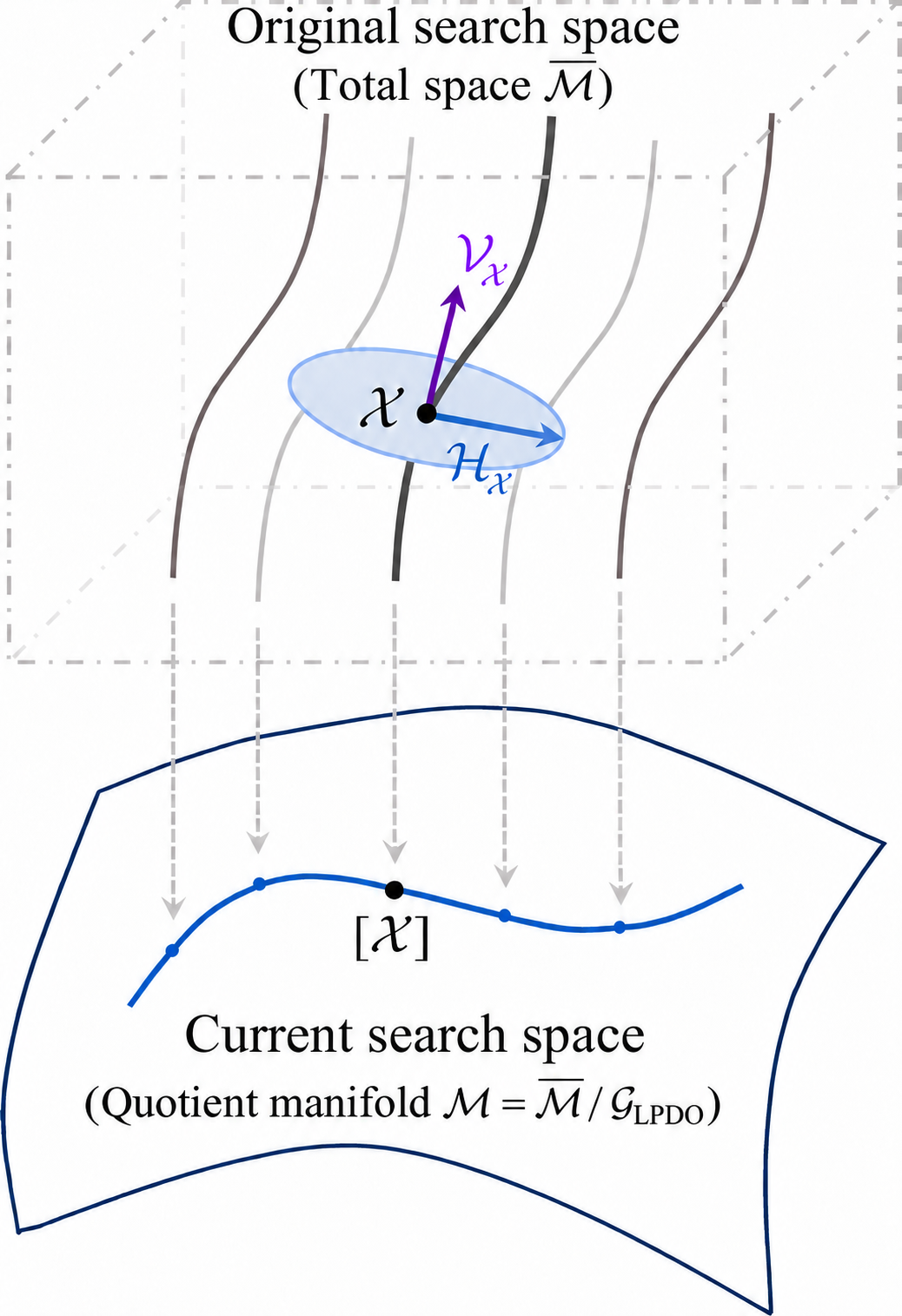}
        \par\vspace*{3mm}
        \end{minipage}%
        \label{subfig:lpdo-quotient-manifold}}%
    \hspace{0.012\textwidth}%
    \subfigure[]{%
        \begin{minipage}[b][75mm][b]{0.288\textwidth}
        \centering
        \includegraphics[width=0.95\linewidth]{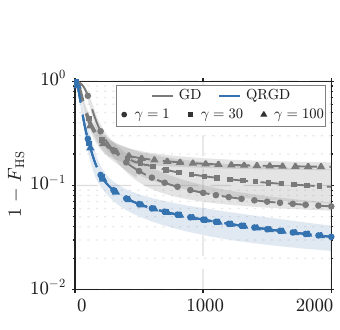}\\[-6.84bp]
        \includegraphics[width=0.95\linewidth,trim=0 22bp 0 0,clip]{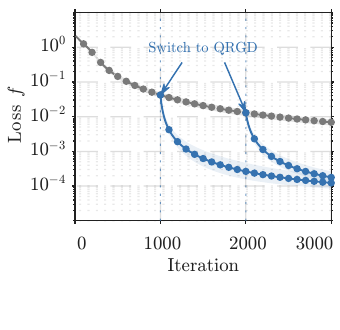}
        \end{minipage}%
        \label{subfig:gauge-aware-optimization}}
    \caption{\textcolor{black}{\textbf{LPDO gauge structure and optimization.} \textbf{a.} Bond transformations $G_k$ and Kraus rotations $U_k$ preserve the density operator. \textbf{b.} Gauge-equivalent LPDOs share a quotient point. In the total space, vertical spaces are tangent to gauge classes, with orthogonal horizontal complements for effective updates. \textbf{c.} Reconstruction of an amplitude-damped $16$-qubit Heisenberg state with noise strength $\epsilon=0.01$ and local measurement window $L=3$. Top: Inserting $G_\gamma=\operatorname{diag}(\gamma,\gamma^{-1},1,\ldots)$ and its inverse on the bond between the 8th and 9th core tensors changes the initial LPDO representative without changing the represented state. For $\gamma=1,30,100$, with each method's step size fixed across scales, the GD overlap-error curves $1-F_{\mathrm{HS}}$ separate, whereas the QRGD curves nearly coincide, illustrating their contrasting sensitivity to representative choice. Bottom: Switching from GD to QRGD at iteration $1000$ or $2000$ accelerates loss reduction compared with continuing GD.}}
    \label{fig: LPDO}
\end{figure*}

\section{Introduction}

Learning quantum many-body states is essential for characterizing quantum phenomena and benchmarking quantum devices. A generic $n$-qubit density matrix, however, contains exponentially many parameters, making unrestricted tomography costly in both measurements and classical post-processing \cite{lanyon2017efficient,anshu2024survey,gebhart2023learning,eisert2020quantum,haah2016sample}. Many physically relevant states have entanglement and correlation structures that allow compact tensor-network descriptions \cite{cirac2021matrix,orus2019tensor,eisert2010colloquium,brandao2013area,landau2015polynomial,dalzell2019locally}.  Based on these low-dimensional structures, a variety of protocols have achieved substantial gains in both measurement complexity and classical post-processing efficiency \cite{cramer2010efficient,guo2024quantum,votto2026learning}.

For one-dimensional systems with low entanglement, matrix-product states (MPSs) and matrix-product operators (MPOs) provide compact representations of pure and mixed states, respectively, with only $\mathcal O(n)$ parameters at fixed bond dimension \cite{verstraete2004matrix,verstraete2006matrix,noh2020efficient,kuwahara2021improved}. Tomography protocols based on these representations have been developed using local reduced density matrices or expectation values \cite{cramer2010efficient,baumgratz2013scalable,baumgratz2013scalable2,xin2017quantum,cotler2020quantum}, as well as randomized measurements and classical-shadow estimates \cite{qin2024quantum,qin2026quantum,qin2024sample,kurmapu2023reconstructing,cai2026online,votto2026learning,qin2025enhancing,tang2025sketch,huang2020predicting}. For mixed-state tomography, however, generic MPO parametrizations do not guarantee positive semidefiniteness and therefore cannot ensure that the reconstructed operator remains a physical density matrix. Locally purified density operators (LPDOs) enforce positivity through a local purification \cite{werner2016positive,guo2025locally}, as illustrated in \cref{subfig:lpdo-gauge-invariance}. This makes them useful for state and process tomography \cite{guo2024quantum,hu2024experimental,torlai2023quantum,mangini2024tensor,white2025unifying}, as well as open-system simulation \cite{werner2016positive,godinez2025riemannian,guo2024locally}.

Although LPDOs guarantee positive semidefiniteness by construction, their purification structure introduces additional gauge freedom beyond the conventional MPO bond gauge. LPDOs inherit the usual bond gauge of MPO representations \cite{schollwock2011density,haegeman2014geometry,pirvu2010matrix} and additionally admit local unitary transformations on their auxiliary Kraus indices \cite{jamadagni2025gauge, guo2025locally}. These transformations change the core tensors without changing the represented density operator, as shown in \cref{subfig:lpdo-gauge-invariance}. In particular, such gauge transformations preserve the initial state and all predicted observables but can lead to \textcolor{black}{different optimization dynamics and loss trajectories under Euclidean gradient descent}, as illustrated in \cref{subfig:gauge-aware-optimization}. \textcolor{black}{Optimization performance therefore depends on the chosen LPDO representative.} Existing geometric approaches have addressed analogous bond-gauge redundancies in MPO and tensor-train optimization \cite{haegeman2014geometry,cai2026tensor,uschmajew2013geometry,cai2022provable,bian2025fast,holtz2012manifolds}. However, a practical framework for LPDOs that jointly treats both bond and Kraus gauge freedoms while enabling scalable optimization remains lacking.

\textcolor{black}{In this work, we identify the effective LPDO gauge group by removing the shared phase redundancy between bond and local Kraus transformations. Then, we prove that the space of gauge-equivalence classes forms a smooth quotient manifold under explicit full-rank conditions and characterize its dimension. Based on that, we construct a gauge-invariant metric informed by the surrounding core tensors and use the induced Riemannian metric on the quotient manifold to develop quotient Riemannian gradient descent (QRGD) and quotient Riemannian conjugate gradient (QRCG).} We evaluate the proposed learning methods on quantum state tomography tasks, including simulated ground states of the critical Ising model, locally noisy mixed states derived from the Heisenberg model, and public randomized-measurement data for \textcolor{black}{$96$-qubit kicked-Ising states prepared on the IBM Brisbane processor} \cite{votto2026learning}. \rev{Representative benchmarks demonstrate improvements in both reconstruction accuracy and measurement efficiency. Compared with Adam, QRCG achieves nearly an order-of-magnitude lower infidelity under the same iteration budget, while separate finite-shot tests show approximately $60\%$ fewer measurement shots are needed to reach the same target fidelity. On experimental data up to $96$ qubits, QRCG-LPDO consistently achieves higher AFC validation scores than Learn-MPO.} \textcolor{black}{These results demonstrate substantial gains in computational speed and sample efficiency for LPDO tomography on a lower-dimensional quotient manifold.}

\section{LPDO Representation and Gauge Structure}

\subsection{LPDO Representation and Notations}

An LPDO represents a positive semidefinite operator as $\bd{\rho}_{\bd{\mcal X}}=\phi(\bd{\mcal X})\phi(\bd{\mcal X})^\dagger$. The purification matrix $\phi(\bd{\mcal X})$ combines the physical indices into rows and the auxiliary Kraus indices into columns. Its tensor cores are $\bd{\mcal X}:=(\mcal X_1,\ldots,\mcal X_n)$, with $\mcal X_k\in\mathbb C^{r_{k-1}\times d_k\times\kappa_k\times r_k}$, and its entries are
\begin{equation}
\label{equ: TT decomposition}
\phi(\bd{\mcal X})^{i_1,\dots,i_n}_{s_1,\dots,s_n}
= \sum_{\{l_j\}} (\mcal X_1)^{i_1,s_1}_{l_1}(\mcal X_2)^{i_2,s_2}_{l_1,l_2}\cdots(\mcal X_n)^{i_n,s_n}_{l_{n-1}}.
\end{equation}
Here, $i_k\in[d_k]$, $s_k\in[\kappa_k]$, and $l_k\in[r_k]$ are physical, Kraus, and bond indices, respectively, where $[q]=\{1,\ldots,q\}$ for positive integer $q$ and $r_0=r_n=1$. The bond dimension controls correlations across each cut, while the Kraus indices allow mixed-state representations. Setting all $\kappa_k=1$ recovers the pure-state MPS case.

We use $R(\mathcal X)$, $K(\mathcal X)$, and $L(\mathcal X)$ for the left-bond, Kraus, and right-bond unfoldings of a four-way core $\mcal{X}$, respectively. The mixed unfolding $L_{\rm mix}(\mathcal X)$ groups the left-bond and physical indices into rows and the Kraus and right-bond indices into columns. The notation $\mathcal X\times_j A$ denotes a mode-$j$ matrix product \cite{kolda2009tensor}. Dimensions and entrywise conventions are given in \cref{app:tensor-conventions}.

\subsection{Effective Gauge Group and Equivalence Classes}

\textcolor{black}{For a given LPDO, the core tensors in Eq.~\eqref{equ: TT decomposition} are not uniquely determined.} Let $G_k\in GL(r_k,\mathbb C)$ be an invertible complex matrix, with $G_0=G_n=I$, and let $U_k\in U(\kappa_k)$ be a local unitary change of basis on the auxiliary Kraus index. Their joint action on core $k$ is
\begin{equation}\label{equ: action}
    \mcal{Y}_k = \mcal{X}_k\times_1 G_{k-1}\times_3 U_k\times_4 G_k^{-\top}, \quad k\in[n]
\end{equation}
On each internal bond, $G_k^{-\top}$ and $G_k$ from adjacent cores contract to the identity, and $U_k$ contracts with $U_k^\dagger$ as $U_kU_k^\dagger=I_{\kappa_k}$. Consequently, $\bd{\rho}_{\bd{\mcal Y}}=\bd{\rho}_{\bd{\mcal X}}$ for $\bd{\mcal Y}=(\mcal Y_1,\ldots,\mcal Y_n)$, as illustrated in \cref{subfig:lpdo-gauge-invariance}. 

To characterize these redundancies, we define a regular parameter space. Let $\mathbb C_*^{r_{k-1}\times d_k\times\kappa_k\times r_k}$ contain cores for which $L_{\rm mix}(\mathcal X_k)$ has full column rank and $R(\mathcal X_k)$ has full row rank. These open rank conditions define the smooth total space $\overline{\mathcal M}:=\prod_{k=1}^n\mathbb C_*^{r_{k-1}\times d_k\times\kappa_k\times r_k}$, of real dimension $2\sum_{k=1}^n r_{k-1}d_k\kappa_kr_k$. Some phase transformations can be represented by both bond and Kraus gauges, so their overlap must be removed when defining the effective gauge group.

\begin{definition}[LPDO Gauge Group and Equivalence Classes]\label{def: group action}
    The bond and Kraus gauge groups are $\mcal G_{\rm bd}:=\prod_{k=1}^{n-1}GL(r_k,\mathbb C)$ and $\mcal U_{\rm ks}:=\prod_{k=1}^nU(\kappa_k)$, respectively. Their product contains the closed central shared-phase subgroup parameterized by $\lambda_1,\ldots,\lambda_n\in U(1)$ subject to $\prod_{k=1}^n\lambda_k=1$:
    \begingroup
    \small
    \[
    \mcal K_{\rm phase}:=\left\{(\bd G,\bd U):
    \begin{aligned}
    U_k&=\lambda_kI_{\kappa_k}, &&k\in[n],\\
    G_k&=(\lambda_1\cdots\lambda_k)I_{r_k}, &&k\in[n-1]
    \end{aligned}
    \right\}.
    \]
    \endgroup
    These elements act trivially in \eqref{equ: action} and form the kernel of the product-group action on $\overline{\mcal M}$. The effective gauge group is therefore
    \[
    \mcal G_{\rm LPDO}:=(\mcal G_{\rm bd}\times\mcal U_{\rm ks})/\mcal K_{\rm phase}.
    \]
    The transformation in \eqref{equ: action} therefore induces the well-defined action $\theta:\mcal G_{\rm LPDO}\times\overline{\mcal M}\to\overline{\mcal M}$, $([\bd G,\bd U],\bd{\mcal X})\mapsto\theta_{[\bd G,\bd U]}(\bd{\mcal X})=\bd{\mcal Y}$, where $[\bd G, \bd U]$ is an equivalence class under $\mcal{K}_{\rm phase}$ and $(\bd G,\bd U)$ is any representative of $[\bd G,\bd U]$. The gauge-equivalence class of $\bd{\mcal X}\in\overline{\mcal M}$ is $[\bd{\mcal X}]:=\{\theta_{[\bd G,\bd U]}(\bd{\mcal X}):[\bd G,\bd U]\in\mcal G_{\rm LPDO}\}$.
\end{definition}

\section{LPDO Quotient Manifold and Riemannian Geometry}
\label{sec:lpdo-quotient-geometry}

\subsection{Quotient Manifold and Vertical Space}

Optimization on the total space encounters redundant gauge directions that change the LPDO cores without changing the represented state. We therefore develop the quotient geometry illustrated in \cref{subfig:lpdo-quotient-manifold} as follows. Proofs of the theorem and propositions in this section are collected in \cref{app:lpdo-geometry-proofs}.
\begin{theorem}
\label{thm:lpdo-quotient-manifold}
The quotient set $\mcal{M}:=\overline{\mcal {M}}/\mcal{G}_{\rm LPDO}:=\{[\bd{\mcal X}]: \bd{\mcal X}\in \overline{\mcal M}\}$ is a quotient manifold of dimension
$$
\dim_{\bb R} (\mcal{M}) = 2\sum_{k=1}^n r_{k-1} d_k \kappa_k r_k - 2\sum_{k=1}^{n-1} r_k^2 - \sum_{k=1}^n \kappa_k^2 + n-1.
$$
    
\end{theorem}

\begingroup
\color{black}
\begin{remark}[Physical interpretation]
Just as wavefunctions differing only by an overall phase represent the same pure state, gauge-equivalent LPDOs represent the same density operator. Bond gauges change internal bond coordinates, while local Kraus rotations change the basis of auxiliary degrees of freedom that are traced out. Neither affects any measurement probability. The quotient dimension equals the number of real core parameters minus the bond and Kraus gauge dimensions, with the $n-1$ term correcting for their shared phase redundancy.
\end{remark}
\endgroup

\textcolor{black}{The quotient tangent space describes first-order updates with gauge redundancy removed. We first characterize the vertical space $\mcal{V}_{\bd{\mcal{X}}}$, tangent to the gauge-equivalence class, and use its metric-orthogonal complement to represent quotient tangent directions.}

\begin{proposition}[Vertical space]\label{prop: vertical space}
For $\bd{\mcal X}\in\overline{\mcal M}$, the vertical space $\mcal V_{\bd{\mcal X}}$ can be parameterized as follows. For $\bd{\eta}\in\mcal V_{\bd{\mcal X}}$,
\begin{equation}\label{equ: vertical space}
\eta_k=\mcal X_k\times_3\Omega_k-\mcal X_k\times_1D_{k-1}+\mcal X_k\times_4D_k^\top,\quad k\in[n].
\end{equation}
Here, $D_k\in\bb C^{r_k\times r_k}$ for $k\in[n-1]$ and $\Omega_k\in\bb C^{\kappa_k\times\kappa_k}$ for $k\in[n]$ generate the first-order changes associated with bond and Kraus gauge transformations, respectively. Their constraints are $D_0=D_n=0$, $\Omega_k^\dagger=-\Omega_k$ for $k\in[n]$, and $\operatorname{Tr}(\Omega_k)=0$ for $k\in[n-1]$, with no trace constraint on $\Omega_n$.
\end{proposition}

\begingroup
\color{black}
\begin{remark}
In \eqref{equ: vertical space}, it follows by differentiating the gauge action, with contributions from the local Kraus rotation and the left and right bond transformations. The skew-Hermitian condition on $\Omega_k$ follows from unitarity, while the trace constraints remove the shared phase redundancy. These directions leave the density operator and all measurement probabilities unchanged to first order.
\end{remark}
\endgroup

\subsection{Gauge-Invariant Metric and Horizontal Space}

\textcolor{black}{The inner product of two quotient tangent vectors must be independent of the gauge-equivalent LPDO representative used for their horizontal lifts.} The ambient Euclidean metric is not generally invariant under the gauge action and therefore does not directly induce a representative-independent quotient metric. To construct an invariant metric, let \(\Phi_k^{\bd{\mcal X}}(\eta_k):=\phi(\mcal X_1,\ldots,\mcal X_{k-1}, \eta_k,\mcal X_{k+1},\ldots,\mcal X_n)\) denote the corresponding purification matrix in \eqref{equ: TT decomposition} with only the $k$th core replaced by $\eta_k$. For $\bd{\xi},\bd{\eta}\in T_{\bd{\mcal X}}\overline{\mcal M}$, we define the environment-induced gauge-invariant metric:
\begin{equation}
\label{equ: PreRieMetric}
\overline{g}_{\bd{\mcal X}} (\bd{\xi}, \bd{\eta}):=
\operatorname{Re} \sum_{k=1}^n
\langle \Phi_{k}^{\bd{\mcal X}}(\xi_k), \Phi_{k}^{\bd{\mcal X}}(\eta_k)\rangle.
\end{equation}
Here, $\operatorname{Re}\langle A,B\rangle = \operatorname{Re}\operatorname{Tr}(A^\dagger B)$ denotes the real part of the Frobenius inner product. The full-rank assumptions on the total space ensure that the metric in \eqref{equ: PreRieMetric} is positive definite. In the next section, we use horizontal lifts to define the induced quotient metric, whose independence of the chosen representative is proved in \cref{app:representative-independence}. To express the horizontal conditions, set $m_k=d_k\kappa_k$ and let $X_{\leq k}$ and $X_{\geq k}$ denote left and right partial contraction matrices, as defined in \cref{app:tensor-conventions}. Define their Gram matrices by
$$
\Lambda_k:=X_{\leq k}^\dagger X_{\leq k},
\quad
\Gamma_k:=X_{\geq k}X_{\geq k}^\dagger,
\quad k\in[n].
$$
At the boundaries, we set $\Lambda_0=\Gamma_{n+1}= 1$. For a square matrix $A\in \bb{C}^{m\times m}$, let $\operatorname{skew}(A)=(A-A^\dagger)/2$ denote its skew-Hermitian matrix part and \(\operatorname{skew}_0(A)=\operatorname{skew}(A)-\operatorname{Tr}(\operatorname{skew}(A))I_m/m\) its traceless skew-Hermitian matrix part. The horizontal space is characterized as follows.
\begin{proposition}[Horizontal space]\label{prop: horizontal space precond}
Under the preconditioned Riemannian metric \eqref{equ: PreRieMetric}, a tangent vector $\bd{\xi}$ belongs to the horizontal space $\mcal H_{\bd{\mcal X}}=\left(\mcal V_{\bd{\mcal X}}\right)^{\perp_{\bar g}}$ if and only if it satisfies the following conditions
\begin{equation}\label{equ: horizontal space preconditioned}
\begin{aligned}
&L(\mcal X_k)^\dagger(I_{m_k}\otimes\Lambda_{k-1})L(\xi_k)\Gamma_{k+1}=\Lambda_k\\
&\quad R(\xi_{k+1})(\Gamma_{k+2}\otimes I_{m_{k+1}})R(\mcal X_{k+1})^\dagger,\quad k\in[n-1].
\end{aligned}
\end{equation}
The Kraus conditions are $\operatorname{skew}_0\left(K(\mcal X_k)\Xi_kK(\xi_k)^\dagger\right)=0$ for $k\in[n-1]$ and $\operatorname{skew}\left(K(\mcal X_n)\Xi_nK(\xi_n)^\dagger\right)=0$, where $\Xi_k:=\Gamma_{k+1}\otimes I_{d_k}\otimes\Lambda_{k-1}^\top$ for $k\in[n]$. 
\end{proposition}
As the metric-orthogonal complement of the vertical space, $\mcal H_{\bd{\mcal X}}$ provides a unique horizontal lift of each quotient tangent vector at the chosen representative. Under the full-rank assumptions, applying the $\bar g$-orthogonal projector $\mcal P^{\bar g}_{\mcal H_{\bd{\mcal X}}}$ amounts to solving a nonsingular real block-tridiagonal system, whose derivation and coefficient blocks are given in \cref{app:preconditioned-projection-blocks}. Let $r = \max r_k$ and $\kappa = \max \kappa_k$, solving the linear system requires $\mcal O\bigl(n(r^2+\kappa^2)^3\bigr)$ operations and $\mcal O\bigl(n(r^2+\kappa^2)^2\bigr)$ memory. These costs exclude assembly of the local coefficient blocks and scale linearly with $n$.

\section{Gauge-Invariant Riemannian Optimization}
\label{sec:gauge-invariant-riemannian-optimization}

We follow the standard framework of Riemannian optimization on quotient manifolds \cite{absil2008optimization,boumal2023introduction}. The quotient metric $g$ is induced by evaluating $\bar g$ on horizontal lifts, which uniquely represent quotient tangent vectors in the horizontal space at a chosen LPDO representative. The definition of horizontal lifts and the derivation of the resulting representative-independent quotient metric are given in \cref{app:representative-independence}. Let $\bar f:\overline{\mcal M}\to\bb R$ be a smooth, gauge-invariant loss function. For $\bd{\mcal X}=(\mcal X_1,\ldots,\mcal X_n)$, write its Euclidean gradient as $\nabla\bar f(\bd{\mcal X})=(\nabla_{\mcal X_1}\bar f(\bd{\mcal X}),\ldots,\nabla_{\mcal X_n}\bar f(\bd{\mcal X}))$. Then the Riemannian gradient can be formulated as 
\begin{lemma}[Riemannian gradient]
\label{lem:preconditioned-total-gradient}
Let \(\bd{\zeta}:=\operatorname{grad}_{\bar g}\bar f(\bd{\mcal X}) =(\zeta_1,\ldots,\zeta_n)\) be the Riemannian gradient on \(\overline{\mcal M}\) with respect to the metric \(\bar g\). Then
\begin{equation}\label{equ: Riemannian gradient}
L(\zeta_k) = (I_{m_k}\otimes\Lambda_{k-1}^{-1})
L(\nabla_{\mcal X_k}\bar f(\bd{\mcal X}))
\Gamma_{k+1}^{-1},
\quad k\in[n].
\end{equation}
\end{lemma}

\begingroup
\color{black}
\begin{remark}
As $\bar f$ is constant along the gauge classes, its Riemannian gradient is orthogonal to all vertical directions and is therefore horizontal. Thus, it is the horizontal lift of the gradient of the induced loss on the quotient manifold \cite[Prop.~9.39]{boumal2023introduction}, so QRGD requires no additional horizontal projection.
\end{remark}
\endgroup

To update LPDO cores, we use the additive retraction $\bar R_{\bd{\mcal X}}(\bd{\eta})=\bd{\mcal X}+\bd{\eta}$. Its local validity and representative independence of the induced quotient retraction are verified in \cref{app:gradient-retraction-derivations}. Using this retraction, quotient Riemannian gradient descent (QRGD) updates the LPDO according to
\[
\bd{\mcal X}^{t+1}
=
\bar R_{\bd{\mcal X}^t}\bigl(
-\alpha_t\operatorname{grad}_{\bar g}\bar f(\bd{\mcal X}^t)
\bigr), \quad t=0,1, \dots
\]
where $\alpha_t>0$ is the step size. Based on QRGD, Quotient Riemannian conjugate gradient (QRCG) combines the negative Riemannian gradient with the previous search direction, transported to the current horizontal space by horizontal projection, as shown in \cref{alg:qrcg-main}. The combination coefficient $\beta_t^{\rm FR}$ follows the Fletcher--Reeves rule \cite{fletcher1964function,sato2022riemannian}, as given in \eqref{equ: FR rule}. \textcolor{black}{These update formulas also apply under the weaker bond-full-rank conditions, with a compatible solve for the horizontal projection, as established in \cref{app:algorithmic-rank-assumptions}.}

\begin{figure}[!tbp]
\begin{minipage}{\linewidth}
\hrule\smallskip
\refstepcounter{algocf}\label{alg:qrcg-main}
\centering\textbf{Algorithm \thealgocf:} Quotient Riemannian conjugate gradient\par
\smallskip\hrule\smallskip
\begin{algorithmic}
\REQUIRE Initial point \(\bd{\mcal X}^0\in\overline{\mcal M}\) and iteration
count \(T\)
\STATE Set \(\bd{\eta}^{-1}=0\) and \(\beta_0^{\rm FR}=0\)
\FOR{\(t=0,\ldots,T-1\)}
\STATE Compute $\beta_t^{\rm FR}$ using \eqref{equ: FR rule}
\STATE Set
\(\bd{\eta}^{t}
=-\operatorname{grad}_{\bar g}\bar f(\bd{\mcal X}^t)
+\beta_t^{\rm FR}
\mcal P_{\mcal H_{\bd{\mcal X}^t}}^{\bar g}(\bd{\eta}^{t-1})\)
\STATE Choose $\alpha_t$ within the local retraction domain and set
\(\bd{\mcal X}^{t+1}
=\bar R_{\bd{\mcal X}^t}(\alpha_t\bd{\eta}^{t})\)
\ENDFOR
\ENSURE \(\bd{\mcal X}^{T}\in\overline{\mcal M}\)
\end{algorithmic}
\smallskip\hrule
\end{minipage}
\end{figure}

\begin{figure*}[t]
	\centering
    \subfigure[{\tt Infidelity, $n=18$}]{\includegraphics[width=0.305\linewidth]{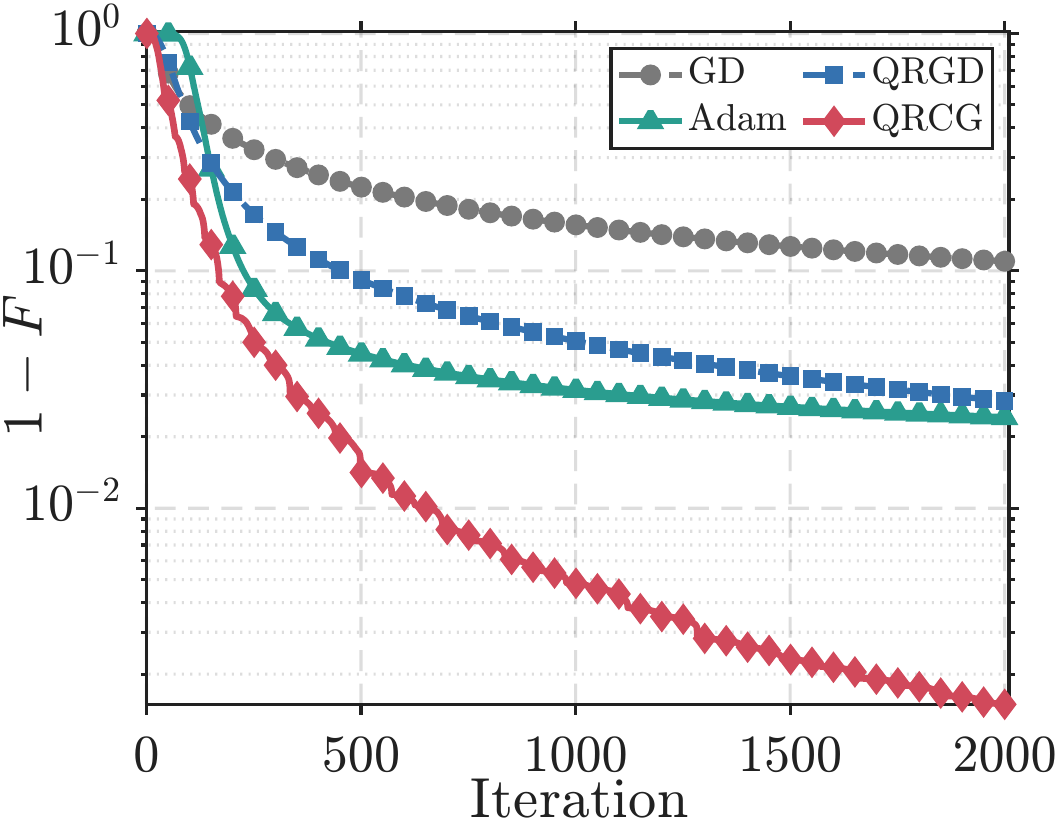}\label{subfig:n18-fidelity}}
    \subfigure[{\tt Best fidelity}]{\includegraphics[width=0.3\linewidth]{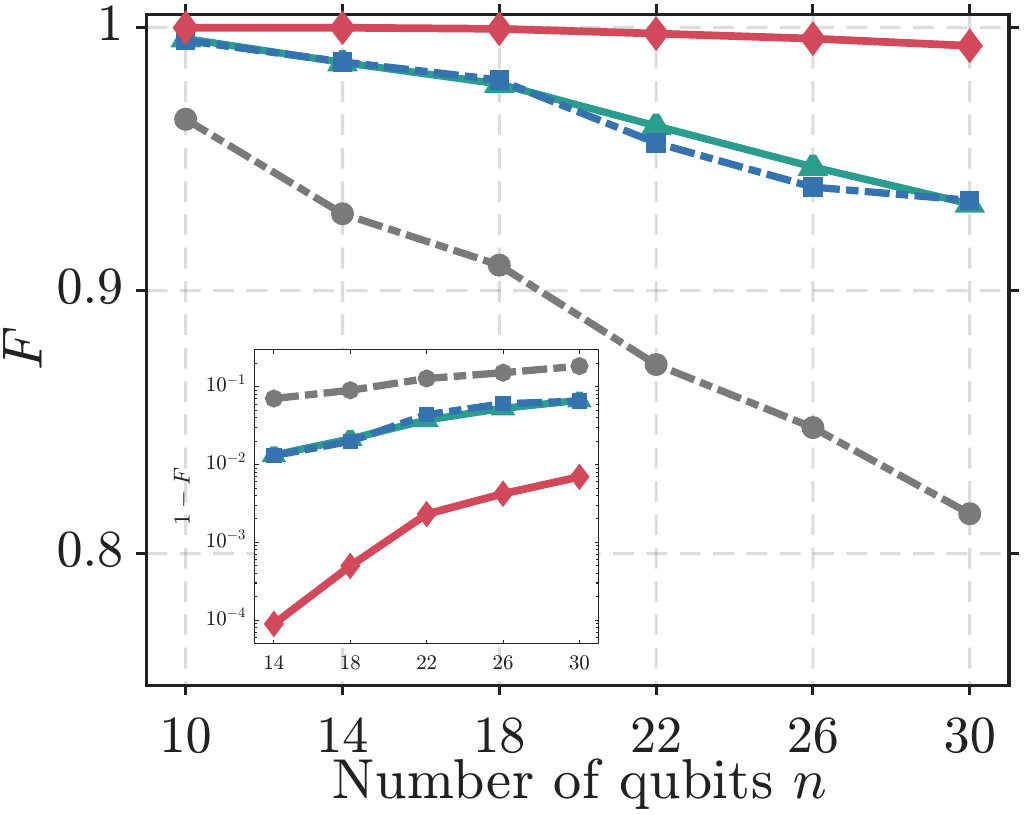}\label{subfig: fidelity scaling}}
    \subfigure[{\tt Time to $F\geq0.95$}]{\includegraphics[width=0.3\linewidth]{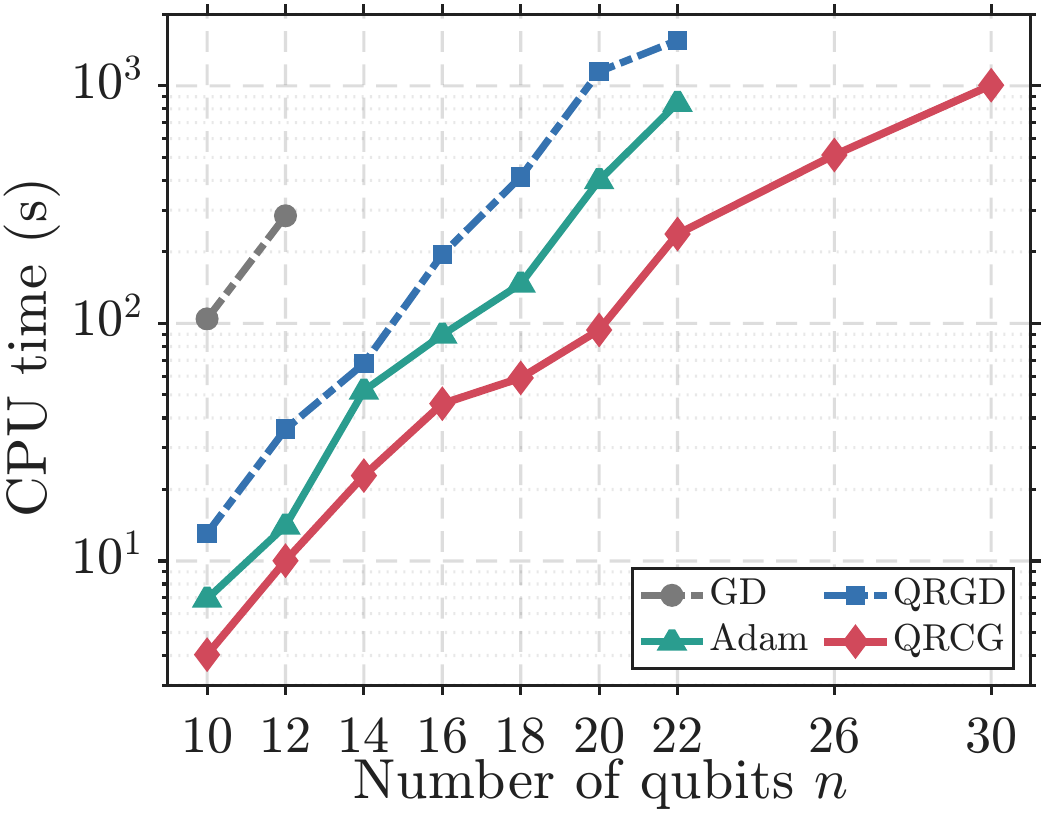}\label{subfig: CPU time}}\\

    \subfigure[{\tt Measurements to $F\geq 0.95$}]{\includegraphics[width=0.3\linewidth]{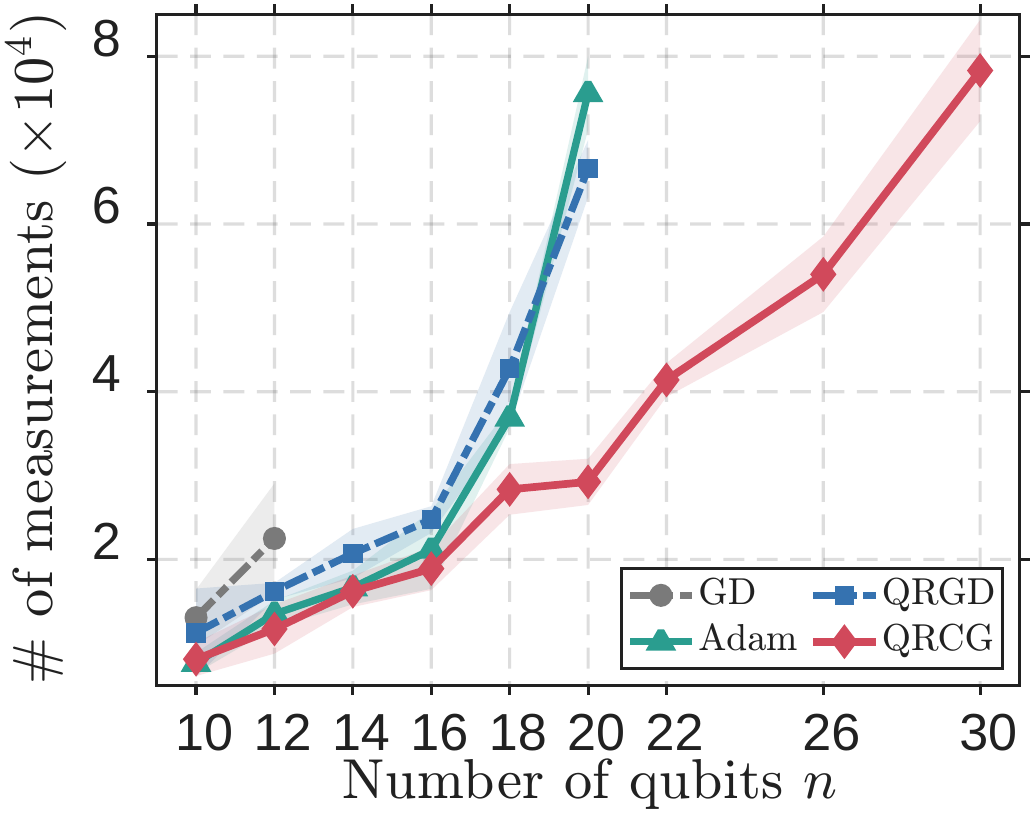}\label{subfig: measurement}}
    \subfigure[{\tt Ising, $n=30$}]{\includegraphics[width=0.3\linewidth]{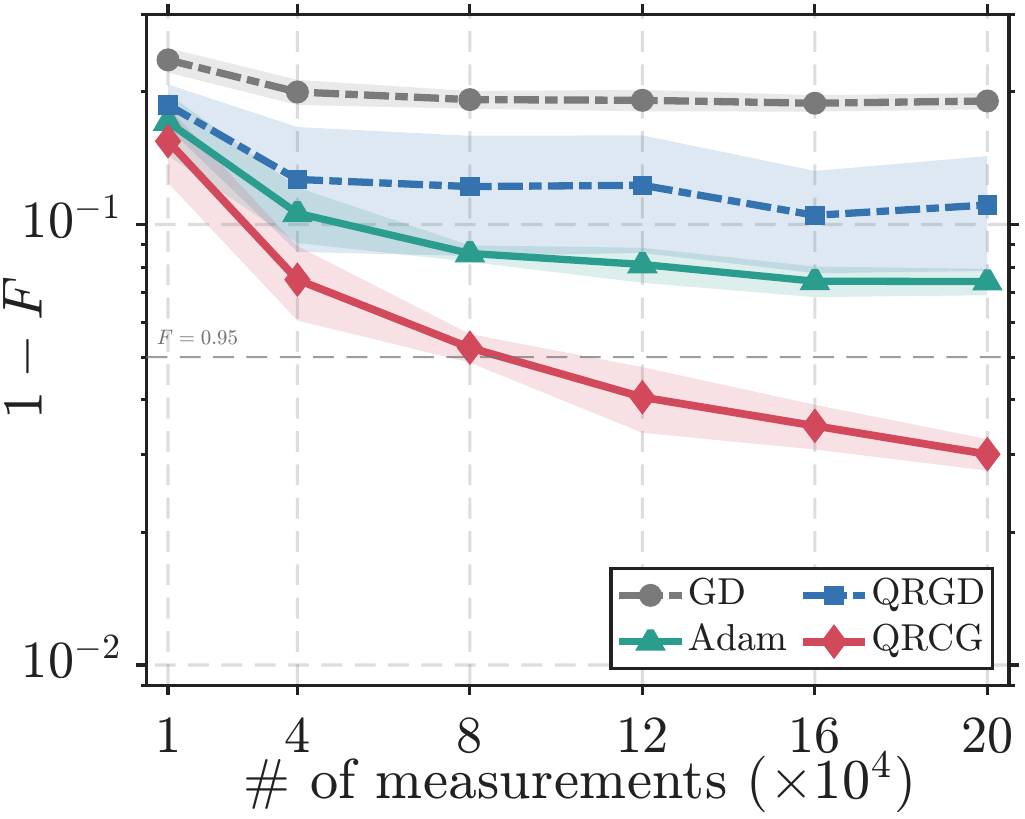}\label{subfig: ising}}
    \subfigure[{\tt Heisenberg, $n=30$}]{\includegraphics[width=0.3\linewidth]{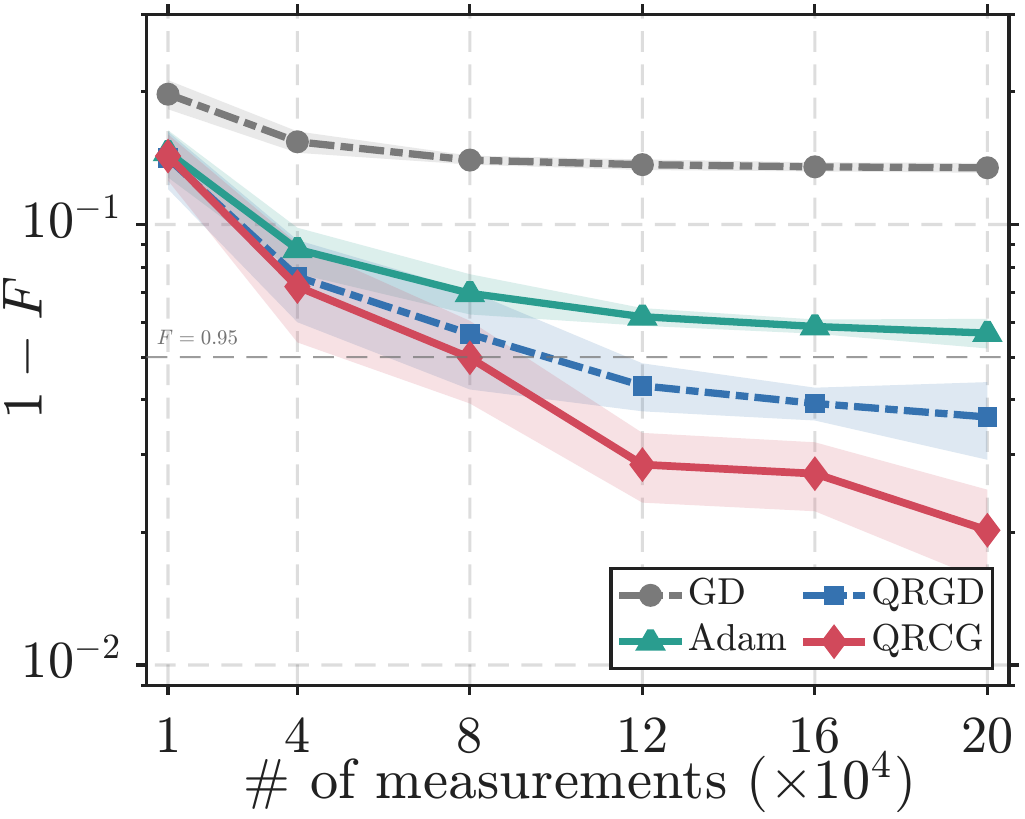}\label{subfig: heisenberg}}

    \caption{\textbf{Performance of different algorithms for QST of 1D ground states.} \textbf{a--c.} Exact local Pauli data for the critical Ising ground state with $L=2$, bond dimension $D_0=16$  and Kraus dimension $\kappa=1$. \textbf{a.} Infidelity $1-F$ versus iteration for $n=18$. \textbf{b.} \textcolor{black}{Best fidelity versus system size, with each algorithm run for $3000$ iterations.} \textbf{c.} CPU time required to reach $F\geq 0.95$. A point is omitted when an algorithm does not reach the threshold. \textbf{d-f.} Finite-shot local Pauli measurement. \textbf{d.} Mean smallest tested shot budget reaching $F\geq 0.95$ for the Ising targets. \textbf{e,f.} Mean best-iterate infidelity versus total measurement shots $M$ for $n=30$ Ising and Heisenberg ground states, respectively. Markers and shading indicate mean $\pm$ s.d. across five independent runs.}
    \label{QST}
\end{figure*}

\begin{figure*}[t]
    \centering
    \hspace*{0.04\linewidth}
    \begin{minipage}[t]{0.42\linewidth}
    \textbf{A}\par\centering
    \includegraphics[width=\linewidth]{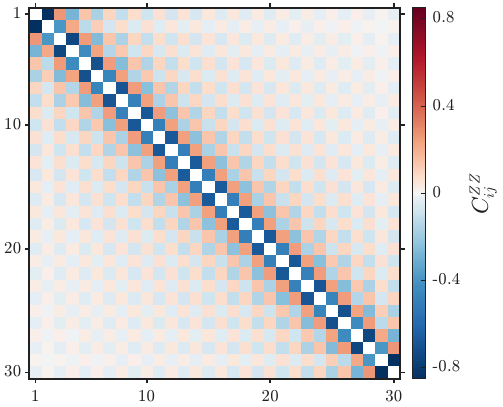}
    \end{minipage}
    \begin{minipage}[t]{0.42\linewidth}
    \textbf{B}\par\centering
    \includegraphics[width=\linewidth]{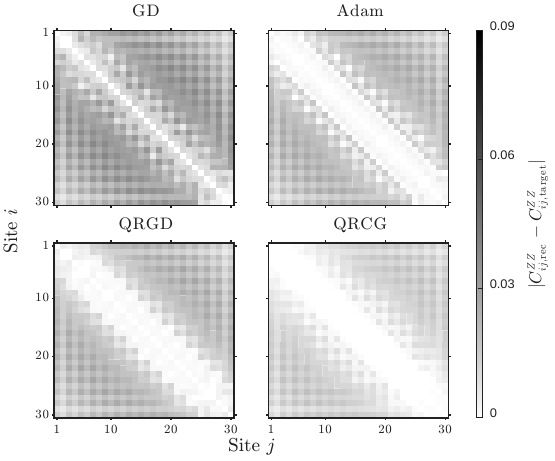}
    \end{minipage}
    \par\smallskip
    \makebox[0.94\linewidth][l]{\textbf{C}}\par
    \includegraphics[width=0.9\linewidth]{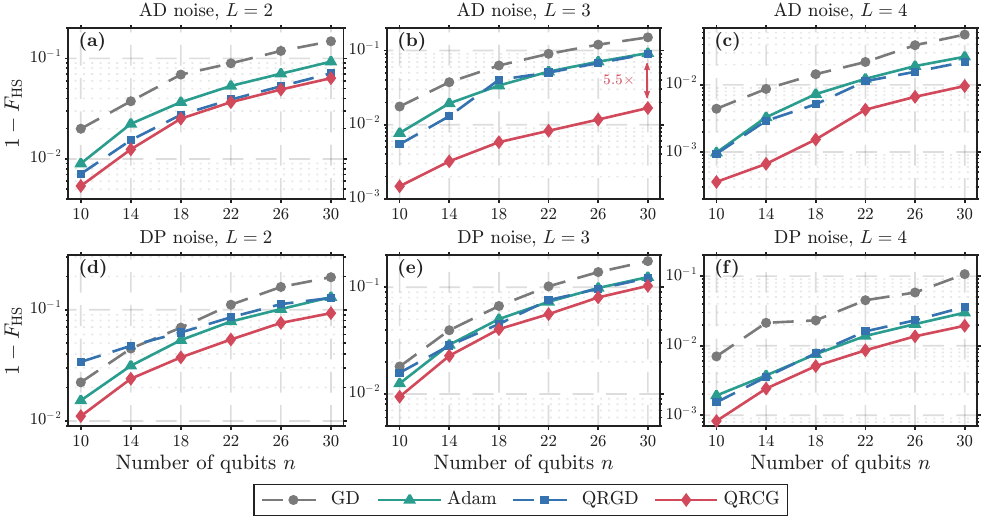}
    \caption{\textbf{Reconstruction of locally noisy 1D Heisenberg ground states.} \textbf{A.} Connected $ZZ$ correlation matrix $C_{ij}^{ZZ}=\langle Z_iZ_j\rangle-\langle Z_i\rangle\langle Z_j\rangle$ for the $n=30$ target after local amplitude-damping (AD) noise at $\epsilon=0.01$. \textbf{B.} Absolute correlation errors $|C_{ij,\rm rec}^{ZZ}-C_{ij,\rm target}^{ZZ}|$ for all four algorithms. \textbf{C.} \textcolor{black}{The normalized HS overlap of the reconstruction results versus system size}, plotted as overlap error $1-F_{\rm HS}$. Subpanels \textbf{a--c} show AD noise for $L=2,3,4$, respectively. Subpanels \textbf{d--f} show DP noise for the same window lengths. Reconstructions use matching bond and Kraus dimensions, and all local Pauli data are evaluated exactly.}
    \label{fig:heinsenberg_best_fid_scale}
\end{figure*}

\begin{figure*}[!t]
    \centering
    \subfigure[{$D=1$}]{\includegraphics[width=0.31\linewidth]{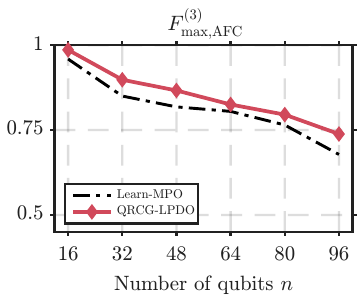}
    \label{subfig:qpu-d1}}
    \subfigure[{$D=2$}]{\includegraphics[width=0.31\linewidth]{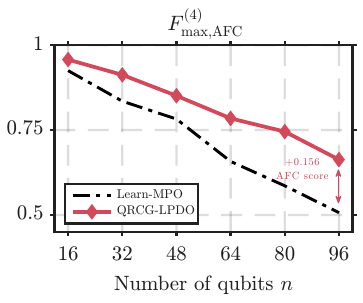}
    \label{subfig:qpu-d2}}
    \subfigure[{$D=2$, $n=96$: $Z$ strings}]{\includegraphics[width=0.31\linewidth]{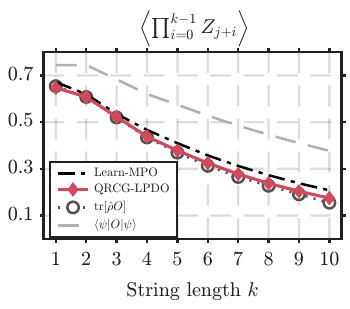}
    \label{subfig:qpu-d2-zstring}}
    \caption{\textbf{Comparison of QRCG-LPDO and Learn-MPO on kicked-Ising data.} \textbf{a,b.} AFC max-overlap validation scores from $n=16$ to $96$. \textbf{c.} Mean contiguous-$Z$-string expectations for $D=2$ and $n=96$. Here $\widehat{\bd \rho}$ is estimated from $2048$ reserved bases, and $|\psi_2\rangle$ is the ideal state in \eqref{equ: kicked Ising state}. Curves average five seeded partitions of the same experimental data, with fixed LPDO initialization.}
    \label{fig:qpu-qrcg-learn-mpo}
\end{figure*}

\section{Quantum State Tomography}
\label{sec: QST}

\subsection{Training Loss and Benchmark Protocols}

We use a least-squares loss to fit the local reduced density matrices (RDMs) of the target state \cite{baumgratz2013scalable,baumgratz2013scalable2,xin2017quantum,guo2024quantum}. For injective matrix product states, RDMs on sufficiently large windows uniquely determine the global state \cite{perez2007matrix,cramer2010efficient}, providing a basis for reconstruction from local data. Let $\bd{\rho}_{\bd{\mcal X}}^{\langle k\rangle}$ denote the RDM of $\bd{\rho}_{\bd{\mcal X}}$ on the contiguous window $\{k,\ldots,k+L-1\}$. \textcolor{black}{We minimize the sum of squared Frobenius-norm errors between the reconstructed and target RDMs,}
\[
\min_{\bd{\mcal X}}
\bar f(\bd{\mcal X})
=\sum_{k=1}^{n-L+1}
\|\bd{\rho}_{\bd{\mcal X}}^{\langle k\rangle}-\widehat{\bd \rho}^{\langle k\rangle}\|_F^2.
\]
We consider both exact and finite-shot data. For exact data, $\widehat{\bd \rho}^{\langle k\rangle}$ is the corresponding RDM of the target state $\bd{\rho}^\star$. For finite-shot data, we estimate the RDMs from measurements in $3^L$ global product-Pauli bases, constructed by periodically repeating each length-$L$ pattern in $\{X,Y,Z\}^{\otimes L}$ along the chain \cite{guo2024quantum,friis2018observation,lanyon2017efficient,araujo2022local}. Each basis is measured with $m$ shots, giving a total measurement budget $M=3^L m$. \textcolor{black}{The same measurement records are reused across overlapping windows to estimate local Pauli expectation values and reconstruct the corresponding RDMs.}

We compare QRGD with GD and QRCG with Adam \cite{kingma2015adam}, a popular optimizer used in tomography protocols \cite{guo2024quantum,kurmapu2023reconstructing,mangini2024tensor,white2025unifying}. All four algorithms use the same initial LPDO representative, with \textcolor{black}{optimal learning rates selected by grid search.} Training details are collected in \cref{app:training-details}.

\subsection{Pure Ground-State Benchmarks}

We first test on the ground state of the open-boundary Ising and Heisenberg Hamiltonians
\begin{equation}
\begin{aligned}
H_{\rm IS}&=-\sum_{i=1}^{n-1}Z_iZ_{i+1}+\sum_{i=1}^{n}X_i,\\
H_{\rm HB}&=\frac14\sum_{i=1}^{n-1}(X_iX_{i+1}+Y_iY_{i+1}+Z_iZ_{i+1}).
\end{aligned}
\label{equ:benchmark-hamiltonians}
\end{equation}
Target states $|\psi\rangle$ are computed using the DMRG algorithm \textcolor{black}{implemented in ITensor} \cite{white1992density,fishman2022itensor}, with maximum bond dimension $D_0=16$. Reconstructions use the target bond profile, $\kappa_k=1$, and $L=2$. We evaluate the pure-target fidelity $F=\langle\psi|\bd{\rho}_{\bd{\mathcal X}}|\psi\rangle$. The Ising benchmark covers accuracy, time, and measurement thresholds, while the $n=30$ finite-shot tests include both models.

In \cref{subfig:n18-fidelity}, QRCG reduces infidelity faster than Adam, and QRGD improves on GD. \rev{At $n=20$, QRCG reaches $F\geq 0.95$ in $94$ seconds, compared with $400$ seconds for Adam (\cref{subfig: CPU time}), corresponding to around a $4$-fold reduction in computation time relative to Adam.} QRCG retains $F>0.99$ through $n=30$ (\cref{subfig: fidelity scaling}). \rev{At $n=30$, QRCG achieves an infidelity of $7.0\times10^{-3}$, compared with $6.7\times10^{-2}$ for Adam, corresponding to a $9.6$-fold reduction.} \rev{Specifically, only QRCG reaches $F\geq 0.95$ at $n=26,30$ within this budget.} These results support the practical benefit of the geometric updates in the tested settings.

\rev{For finite-shot data, \cref{subfig: measurement} shows that QRCG reaches $F\geq 0.95$ at $n=20$ with a mean tested threshold of around $3.0\times10^4$ shots, compared with around $7.5\times10^4$ for Adam, reducing the measurement requirement by approximately $60\%$.} These are thresholds on the tested shot grids under the prescribed optimization budgets. As shown in \cref{subfig: ising,subfig: heisenberg}, QRCG also gives lower infidelity than Adam, and QRGD improves on GD, for both targets at the same measurement budget.

\subsection{Noisy Heisenberg Mixed States}

We next test mixed-state reconstruction using locally noisy ground states of $H_{\rm HB}$ in \eqref{equ:benchmark-hamiltonians}. Its ground state $|\psi_0\rangle$ is approximated by DMRG with maximum bond dimension $D_0=16$, and we denote $\bd{\rho}_0=|\psi_0\rangle\langle\psi_0|$. To generate mixed-state targets, we independently apply either an amplitude-damping (AD) or depolarizing (DP) channel to each qubit with noise strength $\epsilon=0.01$ \cite{nielsen2000quantum}. For $\mu\in\{\mathrm{AD},\mathrm{DP}\}$, the resulting $n$-qubit noisy state is
\[
\bd{\rho}_\mu = \left(\prod_{k} \mathcal E_k^\mu\right) 
(\bd{\rho}_0).
\]
where $\mathcal E_k^\mu$ acts nontrivially only on the $k$th qubit. The two local noise channels are defined as
\begin{equation*}
\begin{aligned}
\mathcal E_k^{\mathrm{DP}}(\bd{\rho})
&=(1-\epsilon)\bd{\rho}+\frac{\epsilon}{3}\left(X_k\bd{\rho} X_k^\dagger+Y_k\bd{\rho} Y_k^\dagger+Z_k\bd{\rho} Z_k^\dagger\right),\\
\mathcal E_k^{\mathrm{AD}}(\bd{\rho})
& =K_{k,0}\bd{\rho} K_{k,0}^\dagger + K_{k,1}\bd{\rho} K_{k,1}^\dagger,
\end{aligned}
\end{equation*}
The AD channel uses the single-qubit Kraus operators $K_0=|0\rangle\langle0|+\sqrt{1-\epsilon}\,|1\rangle\langle1|$ and $K_1=\sqrt{\epsilon}\,|0\rangle\langle1|$, where $K_{k,\alpha}$ denotes $K_\alpha$ acting on the $k$th qubit. The corresponding local Kraus dimensions are $\kappa_k=2$ for AD and $\kappa_k=4$ for DP, and the reconstructions use the same dimensions as their targets.

Since Uhlmann fidelity is difficult to evaluate directly for mixed states, we use the widely adopted normalized Hilbert--Schmidt overlap \cite{guo2024quantum,votto2026learning}:
\begin{equation}
F_{\rm HS}(\bd{\rho},\bd{\rho}^\star)
=\frac{\Tr(\bd{\rho}\bd{\rho}^\star)}
{\sqrt{\Tr(\bd{\rho}^2)\Tr((\bd{\rho}^\star)^2)}}
\end{equation}
The correlation maps in \cref{fig:heinsenberg_best_fid_scale} show that QRCG reproduces the target $ZZ$ correlations most closely among the four methods. Consistent with this comparison, QRCG achieves higher $F_{\rm HS}$ than Adam across the tested AD and DP instances, while QRGD improves on GD. \textcolor{black}{For the $30$-qubit AD target with $L=3$, QRCG achieves $F_{\rm HS}=0.983$ compared with $0.908$ for Adam, corresponding to a $5.5$-fold reduction in overlap error.} Increasing the window size $L$ further improves reconstruction accuracy in these experiments, as it incorporates correlations involving more sites into the fitting objective.

\textcolor{black}{We further conduct an ablation study on a $16$-qubit AD instance with $\epsilon=0.01$ and $L=3$ to examine sensitivity to representative choice and the acceleration provided by QRGD, as shown in \cref{subfig:gauge-aware-optimization}. We vary the initial LPDO representative by inserting $G_\gamma=\operatorname{diag}(\gamma,\gamma^{-1},1,\ldots)$ and its inverse on the bond between the 8th and 9th core tensors, leaving the represented state unchanged. For $\gamma=1,30,100$, with each method's step size fixed across scales, the GD overlap-error curves separate, whereas the QRGD curves nearly coincide. Switching from GD to QRGD at iteration $1000$ or $2000$ further accelerates loss reduction compared with continuing GD.}

\subsection{\textcolor{black}{Reconstruction of Kicked-Ising States from IBM Brisbane Data}}

We benchmark QRCG-LPDO against Learn-MPO \cite{votto2026learning} using public randomized-measurement data for \textcolor{black}{$96$-qubit kicked-Ising states prepared on the IBM Brisbane processor} \cite{votto2026learning}. In the absence of noise, the depth-$D$ kicked-Ising circuit prepares $|\psi_D\rangle$:
\begin{equation}
\label{equ: kicked Ising state}
\begin{aligned}
\left[\prod_{j=1}^{95}\exp\!\left(\tfrac{\mathrm{i}\pi}{4}Z_jZ_{j+1}\right)\prod_{j=1}^{96}\exp\!\left(-\tfrac{\mathrm{i}\pi}{8}X_j\right)\right]^D |0\rangle^{\otimes 96},
\end{aligned}
\end{equation}
where $D\in\{1,2\}$. Preparation and readout noise instead make the measurements consistent with an effective mixed state $\bd{\rho}_D$ rather than the ideal state $|\psi_D\rangle\langle\psi_D|$. The public release contains $3072$ local randomized measurement bases for $D=1$ and $6144$ for $D=2$, with $1024$ shots per basis. For each basis, independently sampled Haar-random single-qubit unitaries are applied before computational-basis readout. The released data specify these unitaries and the resulting 96-bit outcomes. We reconstruct the reduced states of the first $n\in\{16,32,48,64,80,96\}$ qubits at both depths.

We use common randomized measurements (CRM) to estimate training reduced density matrices (RDMs) and compare QRCG-LPDO with Learn-MPO on the same data partitions \cite{votto2026learning}. \textcolor{black}{We choose QRCG-LPDO parameters $(L,r,\kappa)=(3,2,2)$ for $D=1$ and $(4,3,2)$ for $D=2$ to obtain induced MPO bond dimensions comparable to those of Learn-MPO, whose settings follow \cite{votto2026learning}.} Specifically, Learn-MPO preserves Hermiticity but does not impose positivity. \textcolor{black}{Details of the data allocation and training budgets are listed in \cref{app:training-details}.}

\textcolor{black}{Following \cite{votto2026learning}, we assess reconstruction accuracy using the normalized max-overlap score $F_{\max,{\rm AFC}}^{(b)}$ as a fidelity proxy, evaluated via approximate factorization conditions (AFC) with block sizes $b=3$ for $D=1$ and $b=4$ for $D=2$.} This score uses local overlaps and purities and is distinct from Uhlmann fidelity. Its definition is given in \cref{app:training-details}. QRCG-LPDO scores higher than Learn-MPO at all tested sizes, as shown in \cref{subfig:qpu-d1,subfig:qpu-d2}. \rev{At $n=96$, the mean AFC score across the five data partitions increases from $0.678$ to $0.738$ for $D=1$ and from $0.507$ to $0.663$ for $D=2$, giving absolute gains of $0.06$ and $0.156$, respectively.}

For an independent observable test, we use $2048$ reserved $D=2$ bases to estimate contiguous $Z$ strings $O_j^{(k)}=\prod_{i=0}^{k-1}Z_{j+i}$ by classical shadows. For each length $k=1,\ldots,10$, \cref{subfig:qpu-d2-zstring} averages over all $n-k+1$ starting sites, while model predictions are contracted directly. QRCG-LPDO is closer to the held-out point estimates at every displayed length, including $k>4$ beyond its four-site fitting window. \rev{At $k=10$, the absolute deviation of the spatially averaged prediction from the held-out mean decreases from $0.0531$ for Learn-MPO to $0.0197$ for QRCG-LPDO.}

\section{Conclusion and Discussion}
We developed a gauge-invariant Riemannian framework for LPDO quantum state tomography by jointly accounting for bond and Kraus gauge freedoms. A metric informed by the surrounding tensor environments, together with explicit gradient and horizontal-projection formulas, yields QRGD and QRCG algorithms that respect gauge equivalence while preserving positivity. Across the tested benchmarks, these methods improve gauge robustness, convergence speed, and reconstruction accuracy. Finite-shot experiments demonstrate lower reconstruction errors at equal measurement budgets and fewer measurements to reach a prescribed accuracy. \textcolor{black}{On experimental data for $96$-qubit kicked-Ising states prepared on the IBM Brisbane processor}, QRCG-LPDO achieves higher AFC validation scores and more accurate predictions of reserved multiqubit observables than the baseline. These results highlight the practical benefits of incorporating LPDO gauge geometry into quantum state learning.

The present geometric construction assumes fixed bond and Kraus dimensions and explicit full-rank conditions. Future work could relax these assumptions to accommodate rank-deficient representations and adaptive dimensions. Another direction is to extend the optimization framework to other quantum learning tasks, including quantum process tomography and learning Lindblad dynamics, with the additional physical constraints required by each task.

\onecolumngrid
\appendix
\section{Technical Details for the LPDO Quotient Geometry}
\label{app:lpdo-geometry-proofs}

\subsection{Tensor Conventions and Rank Regularity}
\label{app:tensor-conventions}

For a generic LPDO core \(\mathcal X\in\mathbb C^{r\times d\times\kappa\times r'}\), where \(r\) and \(r'\) are the left and right bond dimensions, respectively, our unfolding conventions are
\begin{equation}\label{equ: appendix unfoldings}
\begin{aligned}
L(\mathcal X)&\in\mathbb C^{rd\kappa\times r'},&
L(\mathcal X)\bigl(l+r(i-1)+rd(s-1),l'\bigr)&=\mathcal X(l,i,s,l'),\\
R(\mathcal X)&\in\mathbb C^{r\times d\kappa r'},&
R(\mathcal X)\bigl(l,i+d(s-1)+d\kappa(l'-1)\bigr)&=\mathcal X(l,i,s,l'),\\
K(\mathcal X)&\in\mathbb C^{\kappa\times rdr'},&
K(\mathcal X)\bigl(s,l+r(i-1)+rd(l'-1)\bigr)&=\mathcal X(l,i,s,l'),\\
L_{\rm mix}(\mathcal X)&\in\mathbb C^{rd\times\kappa r'},&
L_{\rm mix}(\mathcal X)\bigl(l+r(i-1),s+\kappa(l'-1)\bigr)&=\mathcal X(l,i,s,l').
\end{aligned}
\end{equation}
Here, \(l\in[r]\), \(i\in[d]\), \(s\in[\kappa]\), and \(l'\in[r']\). The same unfolding conventions apply to perturbation tensors of the corresponding dimensions. Thus, under the mode-$j$ matricization convention of \cite{kolda2009tensor}, $R(\mcal X)=(\mcal X)_{(1)}$, $K(\mcal X)=(\mcal X)_{(3)}$, and $L(\mcal X)=(\mcal X)_{(4)}^\top$. For an $N$-way tensor, $\mcal X\times_j A$ denotes the standard mode-$j$ matrix product. The unfoldings in \eqref{equ: appendix unfoldings} then obey
\begin{equation}
\begin{aligned}
&K(\mcal X_k\times_3U_k)=U_kK(\mcal X_k),\quad L(\mcal X_k\times_4G_k^\top)=L(\mcal X_k)G_k,\\
&R(\mcal X_k\times_1G_{k-1})=G_{k-1}R(\mcal X_k),\quad L_{\rm mix}(\mcal X_k\times_3U_k\times_4G_k^\top)=L_{\rm mix}(\mcal X_k)(G_k\otimes U_k^\top).
\end{aligned}
\label{equ: appendix mode product identities}
\end{equation}
The mixed unfolding $L_{\rm mix}(\mcal X_k)$ maps the combined Kraus and right-bond index to the left-bond--physical index. Full column rank makes this map injective and implies $\rank L(\mcal X_k)=r_k$ and $\rank K(\mcal X_k)=\kappa_k$, while $\rank R(\mcal X_k)=r_{k-1}$ remains an independent condition. Because these rank conditions are open, $\overline{\mcal M}$ is an open smooth manifold with real dimension $\dim_{\mathbb R}\overline{\mcal M}=2\sum_{k=1}^n r_{k-1}d_k\kappa_kr_k$. The identities in \eqref{equ: appendix mode product identities} show that the invertible gauge transformations preserve these ranks and hence act on $\overline{\mcal M}$. The shared-phase subgroup $\mcal K_{\rm phase}$ is closed and central and acts trivially.

\textcolor{black}{The left and right partial contractions $X_{\leq k}$ and $X_{\geq k}$ are defined recursively as follows.} Set $m_k=d_k\kappa_k$ and initialize $X_{\leq0}=X_{\geq n+1}=1$. Then
$$
 X_{\leq k} =(I_{m_k}\otimes X_{\leq k-1})L(\mathcal X_k),\quad  X_{\geq k}=R(\mathcal X_k)(X_{\geq k+1}\otimes I_{m_k}), \quad k\in [n] 
$$
Here, \(X_{\leq k}\in\mathbb C^{(\prod_{j=1}^{k}m_j)\times r_k}\) contracts the first \(k\) cores with the right bond left open, while \(X_{\geq k}\in\mathbb C^{r_{k-1}\times(\prod_{j=k}^{n}m_j)}\) contracts the last \(n-k+1\) cores with the left bond left open. The full rank conditions of $L(\mathcal X_k)$ and $R(\mathcal X_k)$ also imply by induction that the left and right partial contractions $X_{\leq k}$ and $X_{\geq k}$ have full column and row rank, respectively. Hence the environment Gram matrices are positive definite and the metric in \eqref{equ: PreRieMetric} is well-defined.

\subsection{Quotient-Manifold Theorem}
\label{app:quotient-manifold-proof}
\textcolor{black}{We use the following lemma to prove \cref{thm:lpdo-quotient-manifold}.}

\begin{lemma}[Theorem 9.18 in \cite{boumal2023introduction}]\label{lemma: verify quotient manifold}
    If the Lie group $\mcal{G}$ acts smoothly, freely and properly on the smooth manifold $\overline{\mcal{M}}$, then the quotient space $\overline{\mcal M}/\mcal{G}$ is a quotient manifold of dimension $\dim \overline{\mcal{M}} - \dim \mcal{G}$.
\end{lemma}

\begin{proof}[Proof of \cref{thm:lpdo-quotient-manifold}]
    Since $\mcal{K}_{\rm phase}$ is a closed normal subgroup of $\mcal{G}_{\rm bd}\times \mcal{U}_{\rm ks}$, the quotient Lie-group theorem implies that $\mcal{G}_{\rm LPDO}$ is a Lie group \cite{lee2013smooth}. By \cref{lemma: verify quotient manifold}, it suffices to verify that the action $\theta$ in \cref{def: group action} is \emph{smooth, proper} and \emph{free}. The action is smooth because matrix multiplication, inversion, and tensor mode products are smooth on their stated domains. \textcolor{black}{It remains to prove properness and freeness.}

For $n=1$, the effective gauge group is $U(\kappa_1)$, with no bond gauges or shared-phase ambiguity. Its action is proper by compactness and free because $L_{\rm mix}(\mcal X_1)U_1^\top=L_{\rm mix}(\mcal X_1)$ and full column rank imply $U_1=I$. The quotient-manifold theorem therefore applies and gives real dimension $2d_1\kappa_1-\kappa_1^2$, consistent with the formula below. 

For $n\geq2$, we use the sequential characterization of properness \cite[Prop.~9.60]{boumal2023introduction}. Let $\bd{\mcal X}^t\to\bd{\mcal X}^*\in\overline{\mcal M}$ and suppose that $\bd{\mcal Y}^t=\theta_{h_t}(\bd{\mcal X}^t)\to\bd{\mcal Y}^*\in\overline{\mcal M}$ for a sequence $(h_t)_{t=1}^{\infty}$ in $\mcal G_{\rm LPDO}$. We show that $(h_t)$ has a convergent subsequence. Choose product-group representatives $(\bd G^t,\bd U^t)$ of $h_t=[\bd G^t,\bd U^t]$. Since $\prod_{k=1}^nU(\kappa_k)$ is compact, there exists a subsequence of $(\bd U^t)_{t=1}^{\infty}$ that converges to $\bd U^*=(U_1^*,\ldots,U_n^*)$. Relabel this subsequence. For the first core tensor, we have
    \[
    L_{\rm mix}(\mcal{Y}_1^t) = L_{\rm mix} (\mcal{X}_1^t)((G_1^t)^{-1}\otimes (U_1^t)^\top),\quad t=1, 2,\dots.
    \]
    \textcolor{black}{Left-multiplying by the left inverse of $L_{\rm mix}(\mcal{X}_1^t)$ gives}
    \[
    (G_1^t)^{-1}\otimes (U_1^t)^\top = (L_{\rm mix} (\mcal{X}_1^t)^\dagger L_{\rm mix} (\mcal{X}_1^t))^{-1} L_{\rm mix} (\mcal{X}_1^t)^\dagger L_{\rm mix} (\mcal{Y}_1^t).
    \]
    Denote the left-hand side by $A_1^t$. The displayed identity shows that $A_1^t$ converges to a matrix $A_1^*$, and passing to the limit in $L_{\rm mix}(\mcal Y_1^t)=L_{\rm mix}(\mcal X_1^t)A_1^t$ gives $L_{\rm mix}(\mcal Y_1^*)=L_{\rm mix}(\mcal X_1^*)A_1^*$. Since both limiting mixed unfoldings have full column rank, $A_1^*$ is nonsingular. Hence $A_1^t$ and $(A_1^t)^{-1}$ are uniformly bounded. Because $U_1^t$ is unitary, the singular values of $A_1^t$ are those of $(G_1^t)^{-1}$, each repeated $\kappa_1$ times. Thus $G_1^t$ is bounded and bounded away from singularity, and it has a subsequence converging to $G_1^*\in GL(r_1,\mathbb C)$. Assume inductively that, after passing to a subsequence, $G_{k-1}^{t}\to G_{k-1}^\ast\in GL(r_{k-1},\mathbb C)$. Define
    \[
    \mathcal Z_k^{t} := \mathcal X_k^{t}\times_1G_{k-1}^{t}\times_3U_k^{t},\quad k\in[n].
    \]
    Then $\mathcal Z_k^{t}$ converges to $\mathcal Z_k^*$ and $L_{\rm mix}(\mcal Z_k^*)$ has full column rank. Moreover, for $k\in[n-1]$, $\mathcal Y_k^{t}=\mcal{Z}_k^{t}\times_4(G_k^{t})^{-\top}$, and hence
    \[
    L_{\rm mix}(\mathcal Y_k^{t}) = L_{\rm mix}(\mathcal Z_k^{t})((G_k^{t})^{-1}\otimes I_{\kappa_k}).
    \]
    By the same argument, $(G_k^t)^{-1}$ and its inverse are uniformly bounded. Thus $G_k^{t}$ has a subsequence converging to a point $G_k^*\in GL(r_k,\mathbb C)$. By induction, all \(G_k^{t}\) have a common convergent subsequence. Hence $\{[\bd{G}^{t},\bd{U}^{t}]\}_{t=\rev{1}}^{\infty}$ has a subsequence converging to $[\bd G^*,\bd U^*]\in\mathcal G_{\rm LPDO}$. This proves properness.

We next prove that the action is free. Suppose that $\theta_h(\bd{\mcal X})=\bd{\mcal X}$ for $h\in\mcal G_{\rm LPDO}$. Choose a product-group representative $(\bd G,\bd U)$ of $h$. It suffices to show that this representative belongs to $\mcal K_{\rm phase}$. Starting with the first core, we obtain
    \[
    \mcal{X}_1\times_3 U_1\times_4 G_1^{-\top} = \mcal{X}_1 \Longrightarrow L_{\rm mix}(\mcal{X}_1)(G_1^{-1}\otimes U_1^\top) = L_{\rm mix}(\mcal X_1).
    \]
    Since $L_{\rm mix}(\mcal X_1)$ has full column rank, $G_1^{-1}\otimes U_1^\top = I_{r_1\kappa_1}$. Thus, there exists a scalar $\lambda_1\in U(1)$ such that $U_1 = \lambda_1 I_{\kappa_1}$ and $G_1 = \lambda_1 I_{r_1}$. Then by induction, suppose we have already proved that $G_{k-1} = (\lambda_1\cdots \lambda_{k-1}) I_{r_{k-1}}$. For the $k$-th core tensor,
    \[
    \mcal{X}_k\times_1 G_{k-1}\times_3 U_k\times_4 G_k^{-\top} = \mcal{X}_k\Longrightarrow (\lambda_1\cdots\lambda_{k-1}) L_{\rm mix}(\mcal{X}_k)(G_k^{-1}\otimes U_k^\top) = L_{\rm mix}(\mcal X_k).
    \]
    By the full-rank condition, $(\lambda_1\cdots\lambda_{k-1})(G_k^{-1}\otimes U_k^\top) = I_{r_k \kappa_k}$. Hence there exists $\lambda_k\in U(1)$ such that
    \[
    G_k = (\lambda_1\cdots\lambda_k) I_{r_k}, \quad U_k = \lambda_k I_{\kappa_k}.
    \]
    For the last core tensor, the induction hypothesis gives
    \[
    G_{n-1} = (\lambda_1\cdots\lambda_{n-1}) I_{r_{n-1}},
    \quad
    U_n = (\lambda_1\cdots\lambda_{n-1})^{-1} I_{\kappa_n}.
    \]
    Let $\lambda_n = (\lambda_1\cdots\lambda_{n-1})^{-1}$. Then $\prod_{k=1}^n \lambda_k = 1$ and $(\bd{G}, \bd{U})\in \mcal{K}_{\rm phase}$. Thus, the group action is free.

    Since the action is smooth, proper and free, the quotient set $\mcal{M}=\overline{\mcal M}/\mcal{G}_{\rm LPDO}$ is a smooth quotient manifold. Its dimension is
    \[
    \dim_{\bb R}\mcal{M}= \dim_{\bb R}\overline{\mcal M}-\dim_{\bb R}\mcal{G}_{\rm LPDO} =2\sum_{k=1}^n r_{k-1}d_k\kappa_kr_k-2\sum_{k=1}^{n-1}r_k^2-\sum_{k=1}^n\kappa_k^2+n-1.
    \]
\end{proof}

\subsection{Vertical-Space Characterization}
\label{app:vertical-space-proof}

\begin{proof}[Proof of \cref{prop: vertical space}]
Denote by $V_{\bd{\mcal X}}$ the set of tangent vectors parameterized by \eqref{equ: vertical space} with the stated constraints. We will prove that $V_{\bd{\mcal X}}=\mcal V_{\bd{\mcal X}}$. Firstly, we show that $V_{\bd{\mcal X}}\subseteq \mcal V_{\bd{\mcal X}}$. Consider a smooth curve $\bd{\gamma}(t)$ within the gauge-equivalence class of $\bd{\mcal X}$:
\[
\bd{\gamma}(t) = (\gamma_1 (t), \dots, \gamma_n(t)), \quad \gamma_k(t) = \mcal{X}_k\times_1 G_{k-1}(t) \times_3 U_k(t)\times_4 G_k^{-\top}(t),
\]
where $G_k(t)=\exp(-tD_k)$ for $k\in[n-1]$ and $U_k(t)=\exp(t\Omega_k)$ for $k\in[n]$, with $G_0(t)=G_n(t)=I$. Thus $D_k=-\dot G_k(0)$ and $\bd{\gamma}(0)=\bd{\mcal X}$. The velocity is $\gamma_k^{\prime}(0) = -\mcal X_k\times_1D_{k-1}+\mcal X_k\times_3\Omega_k+\mcal X_k\times_4D_k^\top$, which indicates that $V_{\bd{\mcal X}}\subseteq \mcal{V}_{\bd{\mcal X}}$.

\textcolor{black}{Since the parameter space and the gauge orbit have the same real dimension, it remains to prove injectivity.} It suffices to show that $\bd\eta=0$ forces all admissible $D_k$ and $\Omega_k$ to vanish. When $n=1$, the equation $\Omega_1K(\mcal X_1)=0$ and full row rank of $K(\mcal X_1)$ imply $\Omega_1=0$. There is no trace constraint, and the vertical dimension is $\kappa_1^2$. The following induction treats $n\geq2$. For the first core $\eta_1 = 0$ gives
\[
\mcal{X}_1\times_3 \Omega_1+\mcal{X}_1\times_4 D_1^\top=0 \Longrightarrow L_{\rm mix}(\mcal{X}_1)\left(D_1\otimes I_{\kappa_1} + I_{r_1}\otimes \Omega_1^\top\right)=0.
\]
Since $L_{\rm mix}(\mcal X_1)$ has full column rank, the matrix in parentheses must vanish. It follows that $\Omega_1=\alpha I_{\kappa_1}$ and $D_1=-\alpha I_{r_1}$ for some $\alpha\in\bb C$. The condition $\Tr(\Omega_1)=0$ then gives $\alpha=0$. Inductively, if $D_{k-1}=0$ for $2\leq k\leq n-1$, the same argument gives $D_k=0$ and $\Omega_k=0$. At the final site, the full-column-rank condition on $L_{\rm mix}(\mcal X_n)$ implies that $K(\mcal X_n)$ has full row rank. Therefore $\mcal X_n\times_3\Omega_n=0$, equivalently $\Omega_nK(\mcal X_n)=0$, implies $\Omega_n=0$. Thus, the only parameter choice producing the zero vector in $V_{\bd{\mcal X}}$ is the trivial one. Combining $V_{\bd{\mcal X}}\subseteq\mcal V_{\bd{\mcal X}}$ with $\dim_{\bb R}V_{\bd{\mcal X}}=\dim_{\bb R}\mcal V_{\bd{\mcal X}}$ yields $V_{\bd{\mcal X}}=\mcal V_{\bd{\mcal X}}$, proving \eqref{equ: vertical space}.
\end{proof}

\subsection{Horizontal-Space Characterization}
\label{app:horizontal-space-proof}

\begin{lemma}\label{lemma: skew orthogonality}
Let $M\in\bb C^{m\times m}$ be a matrix. \textcolor{black}{The following equivalences hold:}
$$ \operatorname{Re}\operatorname{Tr}(M\Omega)=0, \  \forall \ \Omega^\dagger=-\Omega \Longleftrightarrow \operatorname{skew}(M)=0,$$
and
\[
\operatorname{Re}\operatorname{Tr}(M\Omega)=0, \ \forall\ \Omega^\dagger=-\Omega,\ \operatorname{Tr}(\Omega)=0 \Longleftrightarrow \operatorname{skew}_0(M)=0.
\]
\end{lemma}

\begin{proof}[Proof of \cref{lemma: skew orthogonality}]
We first prove the first claim. Note that any matrix can be decomposed as a Hermitian term and a skew-Hermitian term. Let $M=\frac12(M+M^\dagger)+\frac12(M-M^\dagger)$. The Hermitian part does not contribute to the real pairing with a skew-Hermitian matrix. Hence only $\operatorname{skew}(M)$ matters. Choosing $\Omega=\operatorname{skew}(M)^\dagger$ gives $\|\operatorname{skew}(M)\|_F^2=0$. Thus $\operatorname{skew}(M)=0$. The converse is immediate.

For the second claim, the admissible matrices $\Omega$ are precisely the traceless skew-Hermitian matrices. The only skew-Hermitian matrices orthogonal to all traceless skew-Hermitian matrices are scalar matrices of the form $i\alpha I_m$, $\alpha\in\bb R$. Therefore the condition is equivalent to
$$ \operatorname{skew}(M)-\frac{\operatorname{Tr}(\operatorname{skew}(M))}{m}I_m=0,$$
which is exactly $\operatorname{skew}_0(M)=0$.
\end{proof}

\begin{proof}[Proof of \cref{prop: horizontal space precond}]
By definition, $\bd{\xi}\in\mcal{H}_{\bd{\mcal X}} \Longleftrightarrow \bar g_{\bd{\mcal X}}(\bd{\xi},\bd{\eta})=0,\ \forall\ \bd{\eta}\in \mcal{V}_{\bd{\mcal X}}$. For the $\bd{\eta}$ parameterized in \cref{prop: vertical space}, we first collect the terms involving $D_k, k\in[n-1]$. The matrix $D_k$ appears only in the $k$-th and $(k+1)$-th core. Hence, its contribution to $\bar g_{\bd{\mcal X}}(\bd{\xi},\bd{\eta})$ is
\[
\operatorname{Re}\left\langle\Phi_k^{\bd{\mcal X}}(\xi_k),\Phi_k^{\bd{\mcal X}}(\mcal{X}_k\times_4 D_k^\top)\right\rangle_F-\operatorname{Re}\left\langle\Phi_{k+1}^{\bd{\mcal X}}(\xi_{k+1}), \Phi_{k+1}^{\bd{\mcal X}}(\mcal{X}_{k+1}\times_1D_k)\right\rangle_F.
\]
Using the contraction and unfolding conventions, this contribution equals
\[
\operatorname{Re}\operatorname{Tr}\left[\Gamma_{k+1}L(\xi_k)^\dagger\bigl(I_{m_k}\otimes \Lambda_{k-1}\bigr)L(\mcal{X}_k)D_k\right]
-
\operatorname{Re}\operatorname{Tr}\left[R(\mcal{X}_{k+1})\bigl(\Gamma_{k+2}\otimes I_{m_{k+1}}\bigr)R(\xi_{k+1})^\dagger\Lambda_kD_k\right].
\]
Since $D_k\in \bb{C}^{r_k\times r_k}$ is arbitrary, this term vanishes for every $D_k$ if and only if
\[
\Gamma_{k+1} L(\xi_k)^\dagger \bigl(I_{m_k}\otimes \Lambda_{k-1}\bigr)L(\mcal{X}_k)=R(\mcal{X}_{k+1})\bigl(\Gamma_{k+2}\otimes I_{m_{k+1}}\bigr)R(\xi_{k+1})^\dagger\Lambda_k.
\]
Taking adjoints of both sides yields the bond condition. Next, we collect the terms involving $\Omega_k$. For each $k$, the contribution is
\[
\operatorname{Re}\operatorname{Tr}\left[ K(\xi_k)^\dagger\Omega_kK(\mathcal X_k)\Xi_k\right]= \operatorname{Re}\operatorname{Tr}\left[K(\mathcal X_k)\Xi_kK(\xi_k)^\dagger\Omega_k\right].
\]
Since the matrices $\Omega_k$ are arbitrary subject to $\Omega_k = -\Omega_k^\dagger, k\in[n]$ and $\operatorname{Tr}(\Omega_k) = 0, k\in[n-1]$, by \cref{lemma: skew orthogonality}, the above term is zero if and only if
\[
\operatorname{skew}_0\left(K(\mathcal X_k) \Xi_k K(\xi_k)^\dagger\right)=0,\ k\in [n-1],\ \operatorname{skew}\big(K(\mcal X_n) \Xi_n K(\xi_n)^\dagger\big)=0.
\]
Combining the conditions obtained from all $D_j$'s and all $\Omega_k$'s proves \cref{prop: horizontal space precond}.
\end{proof}

\section{Horizontal Projection System and Coefficient Blocks}
\label{app:preconditioned-projection-blocks}

\subsection{Orthogonal decomposition and projection variables}

\textcolor{black}{We compute the horizontal projection by solving for the vertical component to subtract from a given perturbation.} Fix \(\bd{\mcal X}\in\overline{\mcal M}\) and \(\bd{\mcal Z}=(\mcal Z_1,\ldots,\mcal Z_n) \in T_{\bd{\mcal X}}\overline{\mcal M}\). The orthogonal direct sum \(T_{\bd{\mcal X}}\overline{\mcal M} =\mcal V_{\bd{\mcal X}}\oplus_{\bar g}\mcal H_{\bd{\mcal X}}\) gives the unique decomposition
\[
\bd{\mcal Z}=\bd{\eta}+\bd{\xi},
\quad
\bd{\eta}=\mcal P_{\mcal V_{\bd{\mcal X}}}^{\bar g}(\bd{\mcal Z}),
\quad
\bd{\xi}=\mcal P_{\mcal H_{\bd{\mcal X}}}^{\bar g}(\bd{\mcal Z}).
\]
Here \(\bd{\eta}\) is vertical and \(\bd{\xi}\) is horizontal. To compute them, set \(D=(D_1,\ldots,D_{n-1})\) and \(\Omega=(\Omega_1,\ldots,\Omega_n)\), and parameterize the vertical component as \(\bd{\eta}(D,\Omega)=(\eta_1,\ldots,\eta_n)\), where
\begin{equation}\label{equ:app-vertical-ansatz}
\eta_k(D,\Omega)
=
-\mcal X_k\times_1D_{k-1}
+\mcal X_k\times_3\Omega_k
+\mcal X_k\times_4D_k^\top,
\quad k\in[n].
\end{equation}
Here \(D_k\in\C^{r_k\times r_k}\) for \(k\in[n-1]\), \(D_0=D_n=0\), \(\Omega_k^\dagger=-\Omega_k\) for \(k\in[n]\), and \(\Tr(\Omega_k)=0\) for \(k\in[n-1]\). For an admissible pair \((D,\Omega)\), define the residual \(\bd{\xi}=\bd{\mcal Z}-\bd{\eta}(D,\Omega)\) componentwise by
\begin{equation}\label{equ:horizontal-projection}
\xi_k
=
\mcal Z_k-\eta_k(D,\Omega)
=
\mcal Z_k+\mcal X_k\times_1D_{k-1}
-\mcal X_k\times_3\Omega_k
-\mcal X_k\times_4D_k^\top,
\quad k\in[n].
\end{equation}
The direct-sum decomposition determines the vertical component uniquely, and the injectivity established in the proof of \cref{prop: vertical space} determines its admissible parameters uniquely. Throughout this appendix, we use column-major vectorization:
\[
\vect(ABC)=(C^\top\otimes A)\vect(B).
\]
For the algebraic formulation, vectorize the unknown matrices as \(\boldsymbol d_k=\vect(D_k)\) for \(k\in[n-1]\) and \(\boldsymbol\omega_k=\vect(\Omega_k)\) for \(k\in[n]\). These vectors are represented in the full ambient complex coordinate space. The skew-Hermitian and trace conditions on \(\Omega_k\) are imposed by the real constraint rows defined below.

\subsection{Projection rows and coefficient blocks}

\noindent\emph{Complex local equations.}
For \(k\in[n-1]\), substituting \eqref{equ:horizontal-projection} into the bond-horizontal condition in \eqref{equ: horizontal space preconditioned} and collecting the coefficients of \(\boldsymbol d_j\) and \(\boldsymbol\omega_j\) yields the bond row
\begin{equation}\label{equ:projection-bond-row}
\mathbb L_k^{D_-}\boldsymbol d_{k-1}
-(\mathbb L_k^{D_+}+\mathbb R_{k+1}^{D_-})\boldsymbol d_k
+\mathbb R_{k+1}^{D_+}\boldsymbol d_{k+1}
-\mathbb L_k^\Omega\boldsymbol\omega_k
+\mathbb R_{k+1}^\Omega\boldsymbol\omega_{k+1}
=b_k^{\rm bd}.
\end{equation}
For \(k\in[n]\), using \(\Omega_k^\dagger=-\Omega_k\) in the Kraus-horizontal condition gives the complex identity
\begin{equation}\label{equ:projection-kraus-complex-row}
\vect\!\left(K(\mcal X_k)\Xi_kK(\xi_k)^\dagger\right)
=
b_k^{\rm kr}
+\mathbb K_k^{D_-}\overline{\boldsymbol d}_{k-1}
-\mathbb K_k^{D_+}\overline{\boldsymbol d}_k
+\mathbb K_k^\Omega\boldsymbol\omega_k.
\end{equation}
\textcolor{black}{The terms independent of the projection parameters are}
\begin{equation}\label{equ:projection-bond-rhs}
b_k^{\rm bd}:=\vect\bigl(
\Lambda_kR(\mcal Z_{k+1})
(\Gamma_{k+2}\otimes I_{m_{k+1}})
R(\mcal X_{k+1})^\dagger-
L(\mcal X_k)^\dagger
(I_{m_k}\otimes\Lambda_{k-1})
L(\mcal Z_k)\Gamma_{k+1}
\bigr),
\quad k\in[n-1],
\end{equation}
and
\begin{equation}\label{equ:projection-kraus-rhs}
b_k^{\rm kr}
:=
\vect\!\left(K(\mcal X_k)\Xi_kK(\mcal Z_k)^\dagger\right),
\quad k\in[n].
\end{equation}
Every term involving \(\boldsymbol d_0\) or \(\boldsymbol d_n\), together with its coefficient block, is understood to be absent.

\begin{figure}[t]
    \centering
    \includegraphics[width=0.98\linewidth]{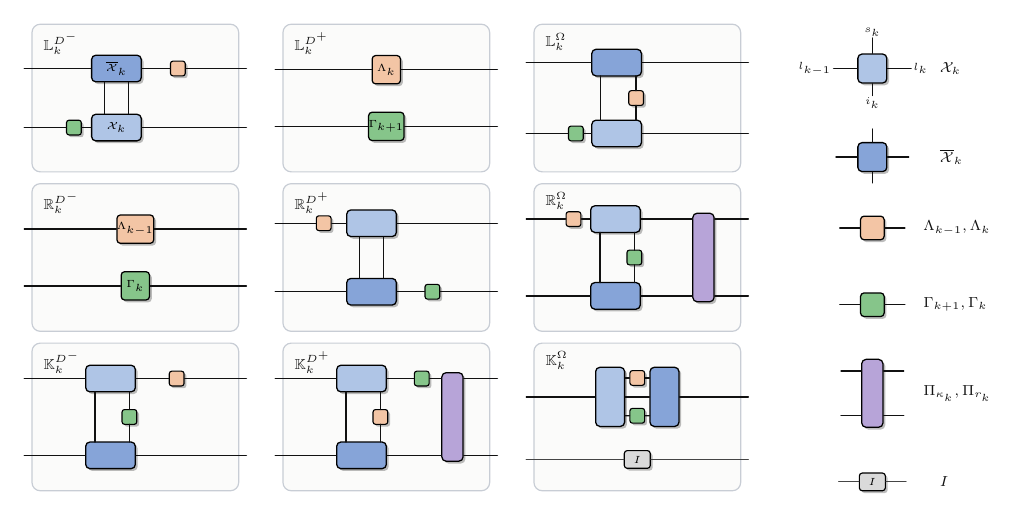}
    \caption{Tensor-network representations of the nine local coefficient blocks. Rows correspond to the \(L\)-, \(R\)-, and \(K\)-side contractions, and columns correspond to \(D_-\), \(D_+\), and \(\Omega\). Internal edges are contracted, and the open horizontal edges form the matrix indices. The purple node denotes the commutation matrix \(\Pi_q\), with \(\Pi_q\vect(A)=\vect(A^\top)\), and the gray node denotes the identity.}
    \label{fig:projection-coefficient-blocks}
\end{figure}

\noindent\emph{Coefficient blocks.}
For fixed \(\bd{\mcal X}\) and its environment matrices, the contractions in \eqref{equ:projection-bond-row} and \eqref{equ:projection-kraus-complex-row} depend linearly on the vectorized local variables: \textcolor{black}{in the Kraus equations}, the bond variables enter through their conjugates, while \(\Omega_k^\dagger=-\Omega_k\) makes the Kraus term linear in \(\boldsymbol\omega_k\). Hence column-major vectorization represents these finite-dimensional maps by the coefficient matrices \(\mathbb L_k^{D_\pm},\mathbb L_k^\Omega\), \(\mathbb R_k^{D_\pm},\mathbb R_k^\Omega\), and \(\mathbb K_k^{D_\pm},\mathbb K_k^\Omega\). Columns associated with the nonexistent boundary variables \(D_0\) and \(D_n\) are omitted. Three representative blocks have the explicit forms
\[
\mathbb L_k^{D_+}=\Gamma_{k+1}^\top\otimes\Lambda_k,
\quad
\mathbb R_k^{D_-}=\Gamma_k^\top\otimes\Lambda_{k-1},
\quad
\mathbb K_k^\Omega
=I_{\kappa_k}\otimes
\bigl(K(\mcal X_k)\Xi_kK(\mcal X_k)^\dagger\bigr).
\]
The remaining blocks follow from the same vectorization procedure. Tensor-network representations of all nine coefficient blocks are collected in Figure~\ref{fig:projection-coefficient-blocks}.

\noindent\emph{Real-coordinate equations.}
The simultaneous appearance of \(\boldsymbol d_k\) and \(\overline{\boldsymbol d}_k\), together with the skew-Hermitian constraints on \(\Omega_k\), makes the projection system real-linear but not complex-linear. We therefore separate its real and imaginary parts using the following identities.

\begin{proposition}[Realification identities]
\label{prop:realification-identities}
For a complex matrix or vector \(W\), define
\[
\operatorname{rvec}(W)
:=
\begin{bmatrix}
\Real\vect(W)\\
\Imag\vect(W)
\end{bmatrix}.
\]
For \(A\in\C^{p\times q}\), define
\[
\mathfrak R(A)=
\begin{bmatrix}
\Real A&-\Imag A\\
\Imag A&\Real A
\end{bmatrix},
\quad
\mathfrak C(A)=
\begin{bmatrix}
\Real A&\Imag A\\
\Imag A&-\Real A
\end{bmatrix}.
\]
Then, for every \(v\in\C^q\),
\[
\operatorname{rvec}(Av)
=\mathfrak R(A)\operatorname{rvec}(v),
\quad
\operatorname{rvec}(A\overline v)
=\mathfrak C(A)\operatorname{rvec}(v).
\]
\end{proposition}

Using this notation, set \(x_k^D=\operatorname{rvec}(D_k)\), \(x_k^\Omega=\operatorname{rvec}(\Omega_k)\), \(y_k^{\rm bd}=\operatorname{rvec}(b_k^{\rm bd})\), and \(y_k^{\rm kr}=\operatorname{rvec}(b_k^{\rm kr})\). For each site, choose full-row-rank real constraint matrices
\[
S_k\in\R^{\textcolor{black}{p_k}\times2\kappa_k^2},
\quad
C_k^\Omega\in\R^{c_k\times2\kappa_k^2},
\quad
(\textcolor{black}{p_k},c_k)=
\begin{cases}
(\kappa_k^2-1,\kappa_k^2+1),&k\in[n-1],\\
(\kappa_n^2,\kappa_n^2),&k=n.
\end{cases}
\]
They are characterized, for all \(W,\Omega\in\C^{\kappa_k\times\kappa_k}\), by
\[
\begin{aligned}
S_k\operatorname{rvec}(W)=0
&\Longleftrightarrow
\begin{cases}
\skwz(W)=0,&k\in[n-1],\\
\skw(W)=0,&k=n,
\end{cases}\\
C_k^\Omega\operatorname{rvec}(\Omega)=0
&\Longleftrightarrow
\begin{cases}
\Omega^\dagger=-\Omega,\ \Tr(\Omega)=0,&k\in[n-1],\\
\Omega^\dagger=-\Omega,&k=n.
\end{cases}
\end{aligned}
\]
Any two full-row-rank choices satisfying these equivalences differ only by nonsingular row transformations and therefore yield equivalent projection systems.

For \(k\in[n-1]\), \cref{prop:realification-identities} gives the real form of the bond row \eqref{equ:projection-bond-row}:
\begin{equation}\label{equ:projection-bond-real-row}
\mathfrak R(\mathbb L_k^{D_-})x_{k-1}^D
-\mathfrak R(\mathbb L_k^{D_+}+\mathbb R_{k+1}^{D_-})x_k^D
+\mathfrak R(\mathbb R_{k+1}^{D_+})x_{k+1}^D
-\mathfrak R(\mathbb L_k^\Omega)x_k^\Omega
+\mathfrak R(\mathbb R_{k+1}^\Omega)x_{k+1}^\Omega
=y_k^{\rm bd}.
\end{equation}
For \(k\in[n]\), realifying \eqref{equ:projection-kraus-complex-row} and applying \(S_k\) gives the real Kraus-horizontal constraint
\begin{equation}\label{equ:projection-kraus-row}
S_k\!\left[
y_k^{\rm kr}
+\mathfrak C(\mathbb K_k^{D_-})x_{k-1}^D
-\mathfrak C(\mathbb K_k^{D_+})x_k^D
+\mathfrak R(\mathbb K_k^\Omega)x_k^\Omega
\right]=0.
\end{equation}
The admissibility conditions add the real constraint row \(C_k^\Omega x_k^\Omega=0\) for \(k\in[n]\). Terms involving \(x_0^D\) or \(x_n^D\), together with their coefficient blocks, are absent.

\subsection{Block-tridiagonal projection system}

\begin{proposition}[Block-tridiagonal projection system]
\label{prop:precond-projection-equations}
Assume \(n\geq2\) and let \(\bd{\mcal Z}\in T_{\bd{\mcal X}}\overline{\mcal M}\). Define the local variables \(z_k=[(x_k^D)^\top,(x_k^\Omega)^\top]^\top\) for \(k\in[n-1]\), and \(z_n=x_n^\Omega\). The projection parameters are the unique solution of the following block-tridiagonal system, which enforces \(\bar g_{\bd{\mcal X}}\)-orthogonality:
\begin{equation}\label{equ:precond-master-projection-system}
\begin{bmatrix}
A_{1,1}&A_{1,2}\\
A_{2,1}&A_{2,2}&A_{2,3}\\
&\ddots&\ddots&\ddots\\
&&&A_{n,n-1}&A_{n,n}
\end{bmatrix}
\begin{bmatrix}
z_1\\z_2\\\vdots\\z_n
\end{bmatrix}
=
\begin{bmatrix}
g_1\\g_2\\\vdots\\g_n
\end{bmatrix}.
\end{equation}
\textcolor{black}{Let \(A_{\bd{\mcal X}}\) denote the displayed coefficient matrix and set \(z=[z_1^\top,\ldots,z_n^\top]^\top\) and \(b_{\bd{\mcal X}}(\bd{\mcal Z})=[g_1^\top,\ldots,g_n^\top]^\top\). Thus \eqref{equ:precond-master-projection-system} is written compactly as \(A_{\bd{\mcal X}}z=b_{\bd{\mcal X}}(\bd{\mcal Z})\).} For the bulk part, \(A_{k,k-1}\) is used for \(2\leq k\leq n-1\), \(A_{k,k}\) for \(k\in[n-1]\), and \(A_{k,k+1}\) for \(1\leq k\leq n-2\). The corresponding coefficient blocks are
{\small
\begin{equation}\label{equ:local-projection-blocks}
A_{k,k-1}
=
\begin{bmatrix}
\mathfrak R(\mathbb L_k^{D_-})&0\\
S_k\mathfrak C(\mathbb K_k^{D_-})&0\\
0&0
\end{bmatrix},
\:
A_{k,k}
=
\begin{bmatrix}
-\mathfrak R(\mathbb L_k^{D_+}+\mathbb R_{k+1}^{D_-})
&-\mathfrak R(\mathbb L_k^\Omega)\\
-S_k\mathfrak C(\mathbb K_k^{D_+})
&S_k\mathfrak R(\mathbb K_k^\Omega)\\
0&C_k^\Omega
\end{bmatrix},
\:
A_{k,k+1}
=
\begin{bmatrix}
\mathfrak R(\mathbb R_{k+1}^{D_+})
&\mathfrak R(\mathbb R_{k+1}^\Omega)\\
0&0\\
0&0
\end{bmatrix}.
\end{equation}
}
The three endpoint blocks are
\[
\begin{aligned}
A_{n-1,n}
&=
\begin{bmatrix}
\mathfrak R(\mathbb R_n^\Omega)\\
0\\
0
\end{bmatrix},
&\quad
A_{n,n-1}
&=
\begin{bmatrix}
S_n\mathfrak C(\mathbb K_n^{D_-})&0\\
0&0
\end{bmatrix},
&\quad
A_{n,n}
&=
\begin{bmatrix}
S_n\mathfrak R(\mathbb K_n^\Omega)\\
C_n^\Omega
\end{bmatrix}.
\end{aligned}
\]
When \(n=2\), the off-diagonal bulk ranges are empty, and these endpoint formulas provide \(A_{1,2}\), \(A_{2,1}\), and \(A_{2,2}\). The right-hand-side blocks are
\[
g_k=
\begin{bmatrix}
y_k^{\rm bd}\\
-S_ky_k^{\rm kr}\\
0
\end{bmatrix},
\quad k\in[n-1],
\quad
g_n=
\begin{bmatrix}
-S_ny_n^{\rm kr}\\
0
\end{bmatrix}.
\]
Under the full-rank conditions defining \(\overline{\mcal M}\), the system matrix is square and nonsingular. Hence its unique solution determines \(\mcal P_{\mcal V_{\bd{\mcal X}}}^{\bar g}(\bd{\mcal Z})\) and \(\mcal P_{\mcal H_{\bd{\mcal X}}}^{\bar g}(\bd{\mcal Z})\) through \eqref{equ:app-vertical-ansatz} and \eqref{equ:horizontal-projection}.
\end{proposition}

\begin{remark}[Dimension count and nonsingularity]
\textcolor{black}{With this notation, the number of real unknowns is} \(N_{\rm var}=2\sum_{k=1}^{n-1}r_k^2+2\sum_{k=1}^n\kappa_k^2\). The bond rows contribute \(2\sum_{k=1}^{n-1}r_k^2\) equations. The Kraus-horizontal rows contribute \(\sum_{k=1}^{n-1}(\kappa_k^2-1)+\kappa_n^2 =\sum_{k=1}^n\kappa_k^2-(n-1)\), whereas the \(\Omega\)-constraint rows contribute \(\sum_{k=1}^{n-1}(\kappa_k^2+1)+\kappa_n^2 =\sum_{k=1}^n\kappa_k^2+(n-1)\). Thus \(N_{\rm eq}=N_{\rm var}\), so \(A_{\bd{\mcal X}}\) is square.

For nonsingularity, suppose \((z_1,\ldots,z_n)\in\ker(A_{\bd{\mcal X}})\). The constraint rows give \(\Omega_k^\dagger=-\Omega_k\) for \(k\in[n]\) and \(\Tr(\Omega_k)=0\) for \(k\in[n-1]\). Define \(\bd{\eta}\) by \eqref{equ:app-vertical-ansatz}. The homogeneous bond and Kraus rows imply \(\bd{\xi}=-\bd{\eta}\in\mcal H_{\bd{\mcal X}}\), while \(\bd{\eta}\in\mcal V_{\bd{\mcal X}}\). Hence \(\bd{\eta}\in\mcal V_{\bd{\mcal X}}\cap\mcal H_{\bd{\mcal X}}=\{0\}\). Injectivity of the vertical parameterization yields \(D_k=0\) for \(k\in[n-1]\) and \(\Omega_k=0\) for \(k\in[n]\). Therefore \(\ker(A_{\bd{\mcal X}})=\{0\}\), and the square system is nonsingular.
\end{remark}

\textcolor{black}{On the larger bond-full-rank domain, where $\rank L(\mcal X_k)=r_k$ and $\rank R(\mcal X_k)=r_{k-1}$ for $k\in[n]$, the system may be singular but remains consistent for the projection right-hand sides. Any solution gives the required horizontal projection, as proved in \cref{app:algorithmic-rank-assumptions}.}

\begin{remark}[Computational and storage complexity]
Assume \(r_k\leq r\) and \(\kappa_k\leq\kappa\). Each block row in \eqref{equ:precond-master-projection-system} couples only \(z_{k-1}\), \(z_k\), and \(z_{k+1}\). The system has \(n\) block rows, the local block dimensions are \(\mcal O(r^2+\kappa^2)\), and the full scalar order is \(\mcal O(n(r^2+\kappa^2))\). Its scalar semibandwidth is \(\mcal O(r^2+\kappa^2)\), independent of \(n\). Standard banded LU or QR factorization therefore requires \(\mcal O\bigl(n(r^2+\kappa^2)^3\bigr)\) operations and \(\mcal O\bigl(n(r^2+\kappa^2)^2\bigr)\) storage \cite[Secs.~4.3, 4.5, and 5.2]{golub2013matrix}. Both costs are linear in the chain length \(n\) for fixed bond and Kraus ranks. Banded LU with partial pivoting is typically cheaper, whereas banded QR avoids Gaussian-elimination pivot growth but has a larger leading constant. These bounds concern the assembled projection system and exclude construction of the local coefficient blocks.
\end{remark}

\section{Quotient Metric and Optimization Details}
\label{app:quotient-optimization-details}

\subsection{Representative independence}
\label{app:representative-independence}

\textcolor{black}{We first define the horizontal lift.} \textcolor{black}{Let $\pi:\overline{\mcal M}\to\mcal M$ denote the quotient projection, $\pi(\bd{\mcal X})=[\bd{\mcal X}]$.} A tangent vector $v\in T_{[\bd{\mcal X}]}\mcal M$ can be represented at $\bd{\mcal X}$ by a total-space tangent vector $\bd{\xi}$ satisfying $D\pi_{\bd{\mcal X}}[\bd{\xi}]=v$. This representation is not unique, since adding a vertical vector leaves its image under $D\pi_{\bd{\mcal X}}$ unchanged. Restricting $\bd{\xi}$ to the horizontal space selects a unique representative, called the horizontal lift of $v$ at $\bd{\mcal X}$ and denoted by $\operatorname{lift}_{\bd{\mcal X}}(v)$. Thus,
$$
\operatorname{lift}_{\bd{\mcal X}}(v)\in\mcal H_{\bd{\mcal X}},
\quad
D\pi_{\bd{\mcal X}}\bigl[\operatorname{lift}_{\bd{\mcal X}}(v)\bigr]=v.
$$

\begin{lemma}[Equivariance of horizontal lifts]
\label{lemma: horizontal-equivariance}
      	Let \(\bd{\mcal Y}=\theta_{[\bd G,\bd U]}(\bd{\mcal X})\) for \([\bd G,\bd U]\in\mcal G_{\rm LPDO}\), where \((\bd G,\bd U)\) is any representative of \([\bd G,\bd U]\) and
\[
\mcal Y_k
=
\mcal X_k\times_1G_{k-1}\times_3U_k\times_4G_k^{-\top},
\quad k\in[n],
\quad G_0=G_n=I.
\]
\textcolor{black}{For \(v\in T_{[\bd{\mcal X}]}\mcal M\), let \(\bd{\xi}_{\bd{\mcal X}}=\operatorname{lift}_{\bd{\mcal X}}(v)\).} Then
\[
\textcolor{black}{\operatorname{lift}_{\bd{\mcal Y}}(v)}
=
      	D\theta_{[\bd G,\bd U]}(\bd{\mcal X})[\bd{\xi}_{\bd{\mcal X}}],
\]
whose \(k\)-th component is \(\xi_{\bd{\mcal X},k}\times_1G_{k-1}\times_3U_k \times_4G_k^{-\top}\).
\end{lemma}

\begin{proof}
      	Set \(\widehat{\bd{\xi}}=D\theta_{[\bd G,\bd U]}(\bd{\mcal X})[\bd{\xi}_{\bd{\mcal X}}]\). Since \(\pi\circ\theta_{[\bd G,\bd U]}=\pi\), the chain rule gives
\[
D\pi_{\bd{\mcal Y}}[\widehat{\bd{\xi}}]
=
D\pi_{\bd{\mcal X}}[\bd{\xi}_{\bd{\mcal X}}]
=
\textcolor{black}{v}.
\]
It remains to verify that \(\widehat{\bd{\xi}}\in\mcal H_{\bd{\mcal Y}}\). The Gram matrices transform as
\[
\Lambda_k^{\bd{\mcal Y}}
=
G_k^{-\dagger}\Lambda_k^{\bd{\mcal X}}G_k^{-1},
\quad
\Gamma_k^{\bd{\mcal Y}}
=
G_{k-1}\Gamma_k^{\bd{\mcal X}}G_{k-1}^{\dagger}.
\]
Substitution into the two sides of the bond-horizontal equation in \cref{equ: horizontal space preconditioned} gives
\[
L(\mcal Y_k)^\dagger(I_{m_k}\otimes\Lambda_{k-1}^{\bd{\mcal Y}})L(\widehat\xi_k)\Gamma_{k+1}^{\bd{\mcal Y}}=G_k^{-\dagger}L(\mcal X_k)^\dagger(I_{m_k}\otimes\Lambda_{k-1}^{\bd{\mcal X}})L(\xi_{\bd{\mcal X},k})\Gamma_{k+1}^{\bd{\mcal X}}G_k^\dagger
\]
and
\[
\Lambda_k^{\bd{\mcal Y}}R(\widehat\xi_{k+1})(\Gamma_{k+2}^{\bd{\mcal Y}}\otimes I_{m_{k+1}})R(\mcal Y_{k+1})^\dagger=G_k^{-\dagger}\Lambda_k^{\bd{\mcal X}}R(\xi_{\bd{\mcal X},k+1})(\Gamma_{k+2}^{\bd{\mcal X}}\otimes I_{m_{k+1}})R(\mcal X_{k+1})^\dagger G_k^\dagger.
\]
The original bond-horizontal equality therefore implies the transformed one.

For the Kraus-horizontal equations, define
\[
M_k=G_k^{-1}\otimes I_{d_k}\otimes G_{k-1}^{\top}.
\]
The unfolding and environment transformations satisfy
\[
K(\mcal Y_k)=U_kK(\mcal X_k)M_k,
\quad
K(\widehat\xi_k)=U_kK(\xi_{\bd{\mcal X},k})M_k,
\quad
M_k\Xi_k^{\bd{\mcal Y}}M_k^\dagger=\Xi_k^{\bd{\mcal X}}.
\]
Consequently,
\[
K(\mcal Y_k)\Xi_k^{\bd{\mcal Y}}K(\widehat\xi_k)^\dagger
=
U_kK(\mcal X_k)\Xi_k^{\bd{\mcal X}}
K(\xi_{\bd{\mcal X},k})^\dagger U_k^\dagger.
\]
Both \(\operatorname{skew}\) and \(\operatorname{skew}_0\) are equivariant under unitary conjugation. Hence all Kraus-horizontal equations are preserved. Thus \(\widehat{\bd{\xi}}\) is horizontal, and uniqueness of the horizontal lift proves the claim.
\end{proof}

\begin{lemma}[Representative independence of the quotient metric]
\label{lem: verify the quotient metric}
\textcolor{black}{For \(v,w\in T_{[\bd{\mcal X}]}\mcal M\), the definition}
\[
\textcolor{black}{g_{[\bd{\mcal X}]}(v,w)}
=
\bar g_{\bd{\mcal X}}\bigl(
\textcolor{black}{\operatorname{lift}_{\bd{\mcal X}}(v)},
\textcolor{black}{\operatorname{lift}_{\bd{\mcal X}}(w)}
\bigr)
\]
is independent of the representative \(\bd{\mcal X}\) and defines a Riemannian metric on \(\mcal M\).
\end{lemma}

\begin{proof}
      	Let \(\bd{\mcal Y}=\theta_{[\bd G,\bd U]}(\bd{\mcal X})\), where \((\bd G,\bd U)\) is any representative of \([\bd G,\bd U]\in\mcal G_{\rm LPDO}\). \textcolor{black}{Write $\bd{\eta}_{\bd{\mcal X}}=\operatorname{lift}_{\bd{\mcal X}}(v)$ and $\bd{\xi}_{\bd{\mcal X}}=\operatorname{lift}_{\bd{\mcal X}}(w)$.} By \cref{lemma: horizontal-equivariance}, the horizontal lifts at \(\bd{\mcal Y}\) are obtained by applying \(D\theta_{[\bd G,\bd U]}(\bd{\mcal X})\) to the corresponding lifts at \(\bd{\mcal X}\). In each term of \eqref{equ: PreRieMetric}, all internal bond-gauge factors contract to the identity in the reconstructed tensor. The remaining \(U_j\) factors act unitarily on the Kraus modes. The Frobenius inner product is therefore preserved, which gives
\[
\bar g_{\bd{\mcal Y}}\bigl(
      	D\theta_{[\bd G,\bd U]}(\bd{\mcal X})[\bd{\eta}_{\bd{\mcal X}}],
      	D\theta_{[\bd G,\bd U]}(\bd{\mcal X})[\bd{\xi}_{\bd{\mcal X}}]
\bigr)
=
\bar g_{\bd{\mcal X}}(\bd{\eta}_{\bd{\mcal X}},\bd{\xi}_{\bd{\mcal X}}).
\]
Thus the value does not depend on the representative. Under the full-rank assumptions, the horizontal lift is uniquely determined and varies smoothly with the LPDO representative. Since $\bar g$ is smooth, evaluating it on horizontal lifts gives a smooth quotient metric. Moreover, every nonzero quotient tangent vector has a nonzero horizontal lift, so positive definiteness follows from that of $\bar g$.

\end{proof}

\subsection{Gradient and retraction derivations}
\label{app:gradient-retraction-derivations}

\begin{proof}[Proof of \cref{lem:preconditioned-total-gradient}]
We take the complex core spaces as real vector spaces. Let \(\bd{\zeta}=\operatorname{grad}_{\bar g}\bar f(\bd{\mcal X})\). For every \(\bd{\eta}=(\eta_1,\ldots,\eta_n)\in T_{\bd{\mcal X}}\overline{\mcal M}\), the definition of the Riemannian gradient gives
\[
\begin{aligned}
\bar g_{\bd{\mcal X}}(\bd{\zeta},\bd{\eta})
&=D\bar f(\bd{\mcal X})[\bd{\eta}]\\
&=\lim_{\epsilon\to0}
\frac{\bar f(\bd{\mcal X}+\epsilon\bd{\eta})-\bar f(\bd{\mcal X})}{\epsilon}\\
&=\operatorname{Re}\sum_{k=1}^n
\operatorname{Tr}\bigl(
L(\eta_k)^\dagger L(\nabla_{\mcal X_k}\bar f(\bd{\mcal X}))
\bigr).
\end{aligned}
\]
The \(k\)-th contribution to the left-hand side is
\[
\operatorname{Re}\operatorname{Tr}\bigl(
L(\eta_k)^\dagger
(I_{m_k}\otimes\Lambda_{k-1})L(\zeta_k)\Gamma_{k+1}
\bigr).
\]
Since \(\eta_k\) is arbitrary,
\[
(I_{m_k}\otimes\Lambda_{k-1})L(\zeta_k)\Gamma_{k+1}
=
L(\nabla_{\mcal X_k}\bar f(\bd{\mcal X})).
\]
\textcolor{black}{The bond-full-rank conditions make \(\Lambda_{k-1}\) and \(\Gamma_{k+1}\) positive definite.} Multiplication by their inverses yields \eqref{equ: Riemannian gradient}.
\end{proof}

\begin{lemma}[Local quotient retraction]
\label{lem:quotient-retraction-well-defined}
The additive map \(\bar R_{\bd{\mcal X}}(\bd{\eta})=\bd{\mcal X}+\bd{\eta}\), restricted to a neighborhood of the zero vector on which the full-rank conditions are preserved, is a retraction on \(\overline{\mcal M}\). For $\bd\eta_{[\bd{\mcal X}]}\in T_{[\bd{\mcal X}]}\mcal M$, set $\bd\eta_{\bd{\mcal X}}=\operatorname{lift}_{\bd{\mcal X}}(\bd\eta_{[\bd{\mcal X}]})\in\mcal H_{\bd{\mcal X}}$. The induced map \(R_{[\bd{\mcal X}]}(\bd{\eta}_{[\bd{\mcal X}]}) =[\bar R_{\bd{\mcal X}}(\bd{\eta}_{\bd{\mcal X}})]\) defines a representative-independent local retraction on \(\mcal M\).
\end{lemma}

\begin{proof}
Because \(\overline{\mcal M}\) is open in the ambient product of core tensor spaces, each \(\bd{\mcal X}\in\overline{\mcal M}\) has a neighborhood of the zero vector in which \(\bd{\mcal X}+\bd{\eta}\) remains in \(\overline{\mcal M}\). On this neighborhood, \(\bar R_{\bd{\mcal X}}(0)=\bd{\mcal X}\) and \(D\bar R_{\bd{\mcal X}}(0)\) is the identity.

    For fixed \([\bd G,\bd U]\in\mcal G_{\rm LPDO}\), the action \(\theta_{[\bd G,\bd U]}\) is linear in the tensor cores. Hence
\[
    \bar R_{\theta_{[\bd G,\bd U]}(\bd{\mcal X})}\bigl(D\theta_{[\bd G,\bd U]}(\bd{\mcal X})[\bd{\eta}]\bigr)
    =
    \theta_{[\bd G,\bd U]}\bigl(\bar R_{\bd{\mcal X}}(\bd{\eta})\bigr).
\]
Changing representatives therefore changes the total-space update only by a gauge transformation. The resulting equivalence class is independent of the representative. Smoothness follows from smoothness of the horizontal lift and $\pi$. The retraction identities are
\[
R_{[\bd{\mcal X}]}(0)=[\bd{\mcal X}],\quad
DR_{[\bd{\mcal X}]}(0)[\bd\eta_{[\bd{\mcal X}]}]=D\pi_{\bd{\mcal X}}[\operatorname{lift}_{\bd{\mcal X}}(\bd\eta_{[\bd{\mcal X}]})]
=\bd\eta_{[\bd{\mcal X}]}.
\]
\end{proof}

\renewcommand{\rev}[1]{\textcolor{black}{#1}}
\subsection{Algorithmic details}
\label{app:algorithmic-details}

\setlength{\algomargin}{0pt}
\begin{algorithm}[H]
\caption{Quotient Riemannian gradient descent}
\label{alg: QRGD}
\begin{algorithmic}[1]
\REQUIRE \textcolor{black}{\(\bd{\mcal X}^0\in\overline{\mcal M}\) and \(T\geq1\)}
\FOR{\(t=0,\ldots,T-1\)}
\STATE Compute
\(\bd{\xi}^t=\operatorname{grad}_{\bar g}\bar f(\bd{\mcal X}^t)\) using
\eqref{equ: Riemannian gradient}
\STATE \textcolor{black}{Choose $\alpha_t$ within the local retraction domain and set}
\(\bd{\mcal X}^{t+1}=\bar R_{\bd{\mcal X}^t}(-\alpha_t\bd{\xi}^t)\)
\ENDFOR
\ENSURE \(\bd{\mcal X}^T\in \overline{\mcal M}\)
\end{algorithmic}
\end{algorithm}

QRCG reuses the previous search direction to accelerate optimization. After updating the LPDO cores, this direction generally no longer belongs to the horizontal space at the new representative. We therefore project it onto the current horizontal space before combining it with the negative Riemannian gradient, as specified in \cref{alg:qrcg-main}. \textcolor{black}{For the additive retraction, this vector transport reduces to horizontal projection at the updated representative.}

Writing $\bd{\xi}^t=\operatorname{grad}_{\bar g}\bar f(\bd{\mcal X}^t)$, the Fletcher--Reeves coefficient is
\begin{equation}\label{equ: FR rule}
\beta_t^{\rm FR}
=
\frac{\bar g_{\bd{\mcal X}^t}(\bd{\xi}^t,\bd{\xi}^t)}
{\bar g_{\bd{\mcal X}^{t-1}}(\bd{\xi}^{t-1},\bd{\xi}^{t-1})},
\quad t\geq1,
\end{equation}
with $\beta_0^{\rm FR}=0$. The horizontal projection preserves gauge equivalence: projecting gauge-related search directions at their corresponding representatives produces gauge-related horizontal directions. Consequently, QRCG preserves gauge equivalence throughout the iterations, provided that the step-size rule gives the same step sizes for equivalent representatives.

\begingroup\color{black}
\subsection{Rank assumptions for the algorithmic updates}
\label{app:algorithmic-rank-assumptions}

The quotient construction in \cref{thm:lpdo-quotient-manifold} assumes full column rank of each mixed unfolding $L_{\rm mix}(\mcal X_k)$. This condition is incompatible with some fixed core dimensions used in our experiments. The QRGD and QRCG updates can nevertheless be defined pointwise under the weaker bond-rank conditions established below.

With all core dimensions fixed and $r_0=r_n=1$, define the open, gauge-invariant domain
\[
\overline{\mcal M}_{\rm bd}:=\left\{\bd{\mcal X}:\rank L(\mcal X_k)=r_k,\,\rank R(\mcal X_k)=r_{k-1},\,k\in[n]\right\}.
\]
It contains $\overline{\mcal M}$ and imposes no additional rank condition on $L_{\rm mix}(\mcal X_k)$ or $K(\mcal X_k)$. The metric remains positive definite because the environment Gram matrices satisfy $\Lambda_{k-1}\succ0$ and $\Gamma_{k+1}\succ0$ for all $k\in[n]$, as shown in \cref{app:tensor-conventions} using only bond full rank. Indeed,
\[
\bar g_{\bd{\mcal X}}(\bd{\xi},\bd{\xi})
=\sum_{k=1}^n\left\|(I_{m_k}\otimes\Lambda_{k-1}^{1/2})L(\xi_k)\Gamma_{k+1}^{1/2}\right\|_F^2
\]
is positive for nonzero $\bd{\xi}$. Then, for a smooth, gauge-invariant loss $\bar f$ on $\overline{\mcal M}_{\rm bd}$, such as the RDM least-squares objective in \cref{sec: QST}, the gradient derivation in \cref{app:gradient-retraction-derivations} still gives \eqref{equ: Riemannian gradient}.

Define $\mcal V_{\bd{\mcal X}}$ by \eqref{equ:app-vertical-ansatz} with its stated parameter constraints, and $\mcal H_{\bd{\mcal X}}=(\mcal V_{\bd{\mcal X}})^{\perp_{\bar g}}$. This parameterization still covers all infinitesimal gauge directions. For $n\geq2$, skew-Hermitian Kraus generators without trace constraints can be made traceless for $k<n$ without changing the generated direction: set $\tau_k=\Tr(\Omega_k)/\kappa_k$ and $a_k=\sum_{j=1}^k\tau_j$, and replace $D_k$ by $D_k+a_kI$ and $\Omega_k$ by $\Omega_k-\tau_kI$ for $k<n$, and $\Omega_n$ by $\Omega_n+a_{n-1}I$. These purely imaginary shifts preserve skew-Hermitian structure and cancel at each core. \textcolor{black}{The vertical and horizontal components remain unique even when their gauge parameters are not.} Moreover, $\bar g_{\bd{\mcal X}}(\operatorname{grad}_{\bar g}\bar f,\bd v)=D\bar f[\bd v]=0$ for every $\bd v\in\mcal V_{\bd{\mcal X}}$, so the gradient is horizontal and QRGD needs no projection.

\begin{proposition}[Projection under bond full rank]
\label{prop:bond-full-rank-projection}
For $n\geq2$ and $\bd{\mcal X}\in\overline{\mcal M}_{\rm bd}$, the complete real system $A_{\bd{\mcal X}}z=b_{\bd{\mcal X}}(\bd{\mcal Z})$ in \eqref{equ:precond-master-projection-system} is consistent for every core perturbation $\bd{\mcal Z}$, and every solution $z_\star$ gives
\[
\mcal P^{\bar g}_{\mcal H_{\bd{\mcal X}}}(\bd{\mcal Z})
=\bd{\mcal Z}-\bd\eta(z_\star)
\]
through \eqref{equ:app-vertical-ansatz} and \eqref{equ:horizontal-projection}.
\end{proposition}

\begin{proof}
\emph{Equivalence with the complete system.} Fix $\bd{\mcal X}$ and define the admissible parameter subspace of \eqref{equ:precond-master-projection-system} by
\[
\mathbb E:=\left\{z\in\mathbb R^{N_{\rm var}}:C_k^\Omega x_k^\Omega=0,\quad k\in[n]\right\}.
\]
The coverage established above gives $\mcal V_{\bd{\mcal X}}=\{\bd\eta(z):z\in\mathbb E\}$. Set $\bd{\xi}(z):=\bd{\mcal Z}-\bd\eta(z)$. The parameter-constraint rows of \eqref{equ:precond-master-projection-system} are equivalent to $z\in\mathbb E$. For such a vector, the bond rows \eqref{equ:projection-bond-real-row} are exactly the bond-horizontal conditions on $\bd{\xi}(z)$ after substitution and realification. The Kraus rows \eqref{equ:projection-kraus-row} similarly express the Kraus-horizontal conditions through $S_k$, with $\Omega_k^\dagger=-\Omega_k$ in \eqref{equ:projection-kraus-complex-row} justified by $z\in\mathbb E$.

By the pairing argument in the proof of \cref{prop: horizontal space precond} and coverage of $\mcal V_{\bd{\mcal X}}$, these conditions are equivalent to $\bd{\xi}(z)\in\mcal H_{\bd{\mcal X}}$. The substitutions and realifications are reversible on $\mathbb E$ and use no full mixed-rank assumption. Thus
\begin{equation}
\label{equ:bond-projection-system-equivalence}
A_{\bd{\mcal X}}z=b_{\bd{\mcal X}}(\bd{\mcal Z})
\quad\Longleftrightarrow\quad
\begin{cases}
z\in\mathbb E,\\
\bd{\mcal Z}-\bd\eta(z)\in\mcal H_{\bd{\mcal X}}.
\end{cases}
\end{equation}

\emph{Consistency and projection.} Bond full rank makes $\bar g_{\bd{\mcal X}}$ positive definite, so the orthogonal-decomposition theorem gives
\[
\bd{\mcal Z}=\bd v+\bd h,\quad
\bd v\in\mcal V_{\bd{\mcal X}},\quad
\bd h\in\mcal H_{\bd{\mcal X}}.
\]
This decomposition exists independently of any solution of the linear system. By coverage, choose $z_v\in\mathbb E$ with $\bd\eta(z_v)=\bd v$. Then $\bd{\mcal Z}-\bd\eta(z_v)=\bd h\in\mcal H_{\bd{\mcal X}}$, and \eqref{equ:bond-projection-system-equivalence} gives $A_{\bd{\mcal X}}z_v=b_{\bd{\mcal X}}(\bd{\mcal Z})$. Thus the system is consistent for every core perturbation $\bd{\mcal Z}$. Now let $z_\star$ be any solution. By \eqref{equ:bond-projection-system-equivalence}, $\bd\eta(z_\star)\in\mcal V_{\bd{\mcal X}}$ and $\bd{\mcal Z}-\bd\eta(z_\star)\in\mcal H_{\bd{\mcal X}}$. Uniqueness of the orthogonal decomposition therefore gives
\[
\mcal P^{\bar g}_{\mcal H_{\bd{\mcal X}}}(\bd{\mcal Z})
=\bd{\mcal Z}-\bd\eta(z_\star).
\]
\end{proof}

The consistent linear system in \cref{prop:bond-full-rank-projection} can be solved using the Moore--Penrose pseudoinverse, yielding $z_\star=A_{\bd{\mcal X}}^+b_{\bd{\mcal X}}(\bd{\mcal Z})$. At bond-full-rank points, the gradient and horizontal projection required by QRGD and QRCG are well defined, with consistency of the projection system sufficient for computing the latter. The stronger rank assumptions are used to establish the smooth quotient manifold in \cref{thm:lpdo-quotient-manifold} and also guarantee unique projection parameters in \cref{prop:precond-projection-equations}.

\endgroup

\section{Training Details}
\label{app:training-details}

\textbf{Simulation settings.} For each simulated target, the reconstruction uses the same bond profile and Kraus dimensions as the target. \textcolor{black}{Within each comparison, all methods share the same initial LPDO. In the gauge test, different representatives are obtained by applying gauge transformations to a common initial LPDO.} The learning rate of each algorithm is selected by grid search under the same iteration budget, while the Adam first- and second-moment parameters are both set to $0.8$ following \cite{guo2024quantum}. \textcolor{black}{All algorithms normalize the LPDO trace to one after each update. For numerical stability, QRGD and QRCG use the regularized inverses $(\Lambda+\delta I)^{-1}$ and $(\Gamma+\delta I)^{-1}$, with $\delta=10^{-10}$.} In the finite-shot experiments, we use $3^L$ periodic global product-Pauli settings and perform $m$ shots for each setting, giving a total measurement budget $M=m3^L$. \textcolor{black}{For each repetition, we report the smallest tested shot budget at which $F\geq0.95$ is reached within the iteration budget.} The gauge and finite-shot results are averaged over five repetitions.

\textbf{\textcolor{black}{IBM reconstruction settings.}} We use the public randomized-measurement data for \textcolor{black}{$96$-qubit kicked-Ising states prepared at depths $D=1$ and $D=2$ on the IBM Brisbane processor} \cite{votto2026learning}. The two datasets contain outcomes for $3072$ and $6144$ random local bases, respectively, with $1024$ shots per basis across all $96$ qubits. For $D=1$, each partition assigns $512$ bases to training and $1536$ to AFC validation, leaving $1024$ unused. For $D=2$, it assigns $3072$ bases to training and $1024$ to AFC validation, reserving the remaining $2048$ for independent observable testing. Since \cite{votto2026learning} does not specify a reproducible assignment of individual bases, we generate five random partitions, use the same partition for both methods, and report the mean. These repetitions probe sensitivity to data partitioning within the same experimental dataset and do not represent independent hardware experiments. QRCG-LPDO uses bond and Kraus dimensions $(r,\kappa)=(2,2)$ for $D=1$ and $(3,2)$ for $D=2$, with $L=3$ and $L=4$, respectively, perturbed identity-purification initialization, and $300$ iterations. \textcolor{black}{Following \cite{votto2026learning}, Learn-MPO uses local radius and maximum MPO bond dimension $(\ell,\chi_{\max})=(2,4)$ for $D=1$ and $(3,8)$ for $D=2$, starting from the bond-one maximally mixed state and performing $20$ bidirectional sweeps of two-site updates. The QRCG-LPDO bond dimensions give induced MPO bond dimensions of at most $r^2=4$ and $9$, respectively, comparable to these Learn-MPO caps.}

\textbf{RDM targets, AFC validation, and observable testing.} For each length-$L$ window, the training RDM is obtained using the common-randomized-measurement estimator of \cite{votto2026learning}, which combines a classical-shadow estimate with a locally depolarized ideal-circuit prior. For AFC validation, partition the first $qb$ qubits into adjacent blocks $B_1,\ldots,B_q$ of size $b$, where $q=\lfloor n/b\rfloor\geq2$, and write $S=\bigcup_{j=1}^qB_j$. Any incomplete final block is excluded. For two states $\rho$ and $\sigma$, define
\begin{equation}
\begin{aligned}
\mathcal O_b(\rho_S,\sigma_S)=\frac{\prod_{j=1}^{q-1}\operatorname{Tr}(\rho_{B_jB_{j+1}}\sigma_{B_jB_{j+1}})}{\prod_{j=2}^{q-1}\operatorname{Tr}(\rho_{B_j}\sigma_{B_j})},\quad
F_{\max,{\rm AFC}}^{(b)}(\rho_S,\sigma_S) =\frac{\mathcal O_b(\rho_S,\sigma_S)}{\max\{\mathcal O_b(\rho_S,\rho_S),\mathcal O_b(\sigma_S,\sigma_S)\}}.
\end{aligned}
\end{equation}
Here, subscripts denote reduced states, empty products equal one, and all denominators are assumed nonzero. Experimental overlap factors are estimated from validation data following \cite{votto2026learning}. The score approximates the normalized max overlap on $S$ and is subject to both factorization and statistical errors. Following \cite{votto2026learning}, we use $b=3$ for $D=1$ and $b=4$ for $D=2$. For each run, we select the checkpoint with the highest validation score, evaluated after each QRCG iteration or completed Learn-MPO sweep, excluding initialization. The reserved $D=2$ data are used only for the subsequent $Z$-string test.

\twocolumngrid
\bibliography{references}

\end{document}